\documentclass{article} 
\usepackage{iclr2027_conference,times}
\usepackage{amsmath,amssymb,amsthm}
\usepackage{graphicx}
\usepackage{booktabs}
\usepackage{multirow}
\usepackage{hyperref}
\usepackage{xspace}
\usepackage[table]{xcolor}
\usepackage{array}
\usepackage{wrapfig}
\usepackage{colortbl}
\usepackage{cleveref}
\usepackage{xspace}
\usepackage{capt-of}
\definecolor{myyellow}{HTML}{FFF2CA}
\newif\ifshowrevisions
\showrevisionsfalse
\DeclareRobustCommand{\rev}[1]{\ifshowrevisions\textcolor{red}{#1}\else#1\fi}
\newenvironment{revision}{\par\begingroup\ifshowrevisions\color{red}\fi}{\par\endgroup}
\theoremstyle{plain}
\newtheorem{proposition}{Proposition}

\theoremstyle{definition}

\theoremstyle{remark}
\newtheorem{remark}[proposition]{Remark}
\crefname{assumption}{Assumption}{Assumptions}
\Crefname{assumption}{Assumption}{Assumptions}

\usepackage{amsmath,amsfonts,bm}

\def\eqref#1{equation~\ref{#1}}

\def\1{\bm{1}}

\DeclareMathAlphabet{\mathsfit}{\encodingdefault}{\sfdefault}{m}{sl}
\SetMathAlphabet{\mathsfit}{bold}{\encodingdefault}{\sfdefault}{bx}{n}

\usepackage{hyperref}
\usepackage{url}

\usepackage{booktabs}
\usepackage{multirow}
\usepackage[table]{xcolor}

\usepackage{graphicx}
\usepackage{wrapfig}
\usepackage{tabularx}
\usepackage{booktabs}
\usepackage[table]{xcolor}
\usepackage{enumitem}

\definecolor{resultyellow}{RGB}{255,248,220}

\definecolor{resultyellow}{RGB}{255,248,220}

\title{Lost Between Agents: How Do Task Instructions Drift Across LLM Agents?}

\author{%
\begin{minipage}[t]{\dimexpr\textwidth-2\tabcolsep\relax}
\centering
\normalfont\normalsize
\setlength{\parskip}{0pt}
\setlength{\parindent}{0pt}
\textbf{Zhuoying Ou\textsuperscript{1},\;
Lejun Zhang\textsuperscript{1},\;
Tong Wan\textsuperscript{2,1},\;
Jiachen Zhu\textsuperscript{1}}\\[1pt]
\textbf{Hongye Bei\textsuperscript{1},\;
Jianghao Lin\textsuperscript{1},\;
Muning Wen\textsuperscript{1},\;
Guanchu Wang\textsuperscript{3}}\\[1pt]
\textbf{Guang Chen\textsuperscript{4},\;
Shangding Gu\textsuperscript{1,5,*}}\\[3pt]
\normalfont\small
\textsuperscript{1}Shanghai Jiao Tong University\quad
\textsuperscript{2}Shanghai Innovation Institute\\[1pt]
\textsuperscript{3}Shanghai Artificial Intelligence Laboratory\\[1pt]
\textsuperscript{4}Tongji University\quad
\textsuperscript{5}University of California, Berkeley\\[3pt]
\textsuperscript{*}Corresponding author: \textit{shangding.gu@sjtu.edu.cn}
\end{minipage}%
}

\iclrfinalcopy
\begin{document}

\maketitle
\fancyhead{}
\renewcommand{\headrulewidth}{0pt}

\begin{abstract}

Multi-agent LLM systems solve complex tasks through communication, and successful collaboration depends on whether important task information is preserved as messages pass between agents. Existing evaluations mainly measure final task performance or overall message similarity, but they do not show what changed during communication or whether those changes actually mattered.
This gap raises a key question: \textit{{how can we identify information loss in agent communication and determine which changes affect downstream behavior?}} Importantly, a change that occurs frequently is not necessarily the one that matters most to the receiving agent.
To address this question, we study sequential task specification handoffs and introduce \textsc{CommAudit}, a protocol for auditing how specifications change as they pass between agents. \textsc{CommAudit} measures both how often task constraints change, which we call \emph{exposure}, and how much those changes affect the executor, which we call \emph{impact}, using matched repair and control interventions.
Using this protocol, we find that repairing the changes identified by \textsc{CommAudit} consistently improves executor accuracy over stylistic controls across communication agents powered by four different LLMs. Moreover, across three benchmarks and four communication agents, the most frequent change type differs from the one with the largest downstream effect in six of twelve settings, while the same change counts can still lead to different repair outcomes.

\end{abstract}

\section{Introduction}
\label{sec:introduction}

Multi-agent LLM systems decompose complex tasks across multiple agents, enabling coordinated solutions that may be difficult for a single model to produce alone~\citep{hong2024metagpt,du2023improving,wu2023autogen,xu2025crab,gu2023safe}. But effective coordination requires something more basic: each agent must understand what it is being asked to do. That understanding forms through communication~\citep{qian2024chatdev,li2023camel}, yet what a message is meant to convey and what the receiving agent acts on can differ~\citep{lin2026agentask,becker2026stay,cemri2026multi}. An agent that reasons correctly about a misunderstood task still gives the wrong answer. System performance therefore depends not only on individual capability but on whether task-relevant information survives each communication step~\citep{zhang2025cut,shen2025understanding,he2026information}; information loss can become a system-level bottleneck even when every participating agent is individually capable. How specifications drift across hops, and which of those changes matter, determine what the executor is ultimately asked to solve.

Existing evaluations offer only partial visibility into this bottleneck. End-to-end performance shows whether the system ultimately succeeded but cannot separate communication failures from reasoning or execution failures~\citep{liu2024agentbench,cemri2026multi}. Message-level similarity indicates how much a specification diverges from its source but not whether the divergence involves task-critical content. Change counts record which alterations occur most often; they cannot say whether frequent changes are the ones the executor responds to~\citep{lin2026agentask,becker2026stay}. Together, they leave the key question open: 
\begin{center}
  \textbf{\textit{how can we identify information loss during agent communication and determine which changes affect downstream behavior?}}  
\end{center}

We study this question through sequential task-specification handoffs, a foundational form of agent delegation in which one agent must convey what should be done before another can act~\citep{zhang2024chain}. \rev{When agents condense or reformulate assignments, the requirements preserved in the handoff shape what the receiving agent attempts to solve. By holding the task and executor fixed, we can measure how changes in those requirements affect execution. We examine the first handoffs to capture early effects and use eight-hop chains to follow their evolution.} Answering it requires separating what changes on the message side from whether those changes matter to the executor. \emph{Exposure} captures how often task-relevant constraints change as a specification passes between agents. \emph{Impact} measures the receiver-side consequence: how executor behavior changes when an identified alteration is repaired rather than left in place. Impact cannot be identified from the transmitted message alone; it must be measured relative to the receiving agent.

\begin{figure*}[t]
  \centering
  \vspace{-8pt}
  \includegraphics[
    width=\textwidth,
    trim={1.0cm 4.8cm 4.3cm 7.3cm},
    clip
  ]{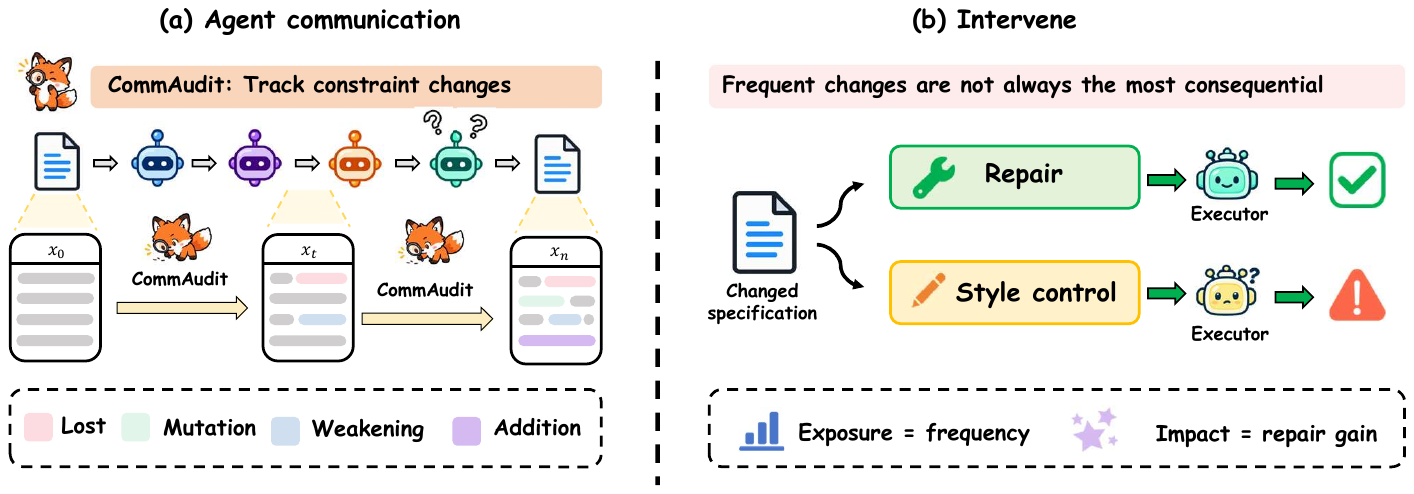}
  \vspace{-20pt}
  \caption{
  \textbf{Overview of \textsc{CommAudit}.}
  \textbf{(a)} Source-anchored constraint tracking labels each change as loss, mutation, weakening, or addition, yielding message-side exposure.
  \textbf{(b)} Matched repair--control interventions estimate the corresponding receiver-side impact.
  The most frequent changes are not necessarily the most consequential.
}
  \vspace{-5pt}
  \label{fig:overview}
\end{figure*}

To measure both, we introduce \textsc{CommAudit}, an intervention-based protocol for auditing task-relevant information in agent communication (\Cref{fig:overview}). CommAudit decomposes the source specification into atomic constraints~\citep{zhou2023instruction,jiang2024followbench} and tracks each as \emph{faithful}, \emph{lost}, \emph{mutated}, or \emph{weakened} across hops, recording additions separately. Impact is estimated by pairing targeted repairs with matched stylistic controls that make equivalent surface edits without touching any constraint.

Repeated relay degrades executor accuracy. On BigCodeBench, repairing the changes CommAudit identifies yields substantially higher executor accuracy than matched stylistic controls across all four communication agents. Across all three benchmarks and four communication agents, the most exposed change type is not the most consequential in six of twelve settings, and tasks with identical change-count vectors yield heterogeneous repair outcomes. Formal analysis~\citep{blackwell1953equivalent} shows that the invariance condition required for exposure to proxy impact fails in every setting we evaluate; communication quality is therefore a joint property of the sender, transmitted message, receiving agent, and downstream task.

We make three contributions:
\begin{itemize}[leftmargin=*]
  \item \textbf{Measurement of consequential information loss.}
We formulate consequential information loss in agent communication as a measurement problem with two dimensions: \emph{exposure}, which measures how often task-relevant constraints change during communication, and \emph{impact}, which measures how these changes affect executor performance.

  \item \textbf{Auditing communication through interventions.}
  We introduce \textsc{CommAudit}, an intervention-based audit protocol that combines source-anchored constraint tracking with targeted repairs and matched stylistic controls. On BigCodeBench, these repairs improve executor accuracy over the controls across all four communication agents.

  \item \textbf{Establishing the exposure--impact gap.}
  Across three benchmarks and four communication agents, the most frequent change type differs from the most consequential in six of twelve settings, while identical change-count vectors yield heterogeneous repair outcomes. We characterize the invariance condition required for change counts to universally predict impact and show that the observed heterogeneity violates this condition.
\end{itemize}


\section{Related Work}
\label{sec:related_work}

\paragraph{Inter-agent communication.}
LLM multi-agent systems span topologies from debate and voting to sequential pipelines. Sequential chains are widely used for staged refinement and long-context decomposition~\citep{zhang2024chain}; sharing intermediate reasoning can narrow the gap between sender intent and receiver interpretation~\citep{zheng2026thought}; latent interaction patterns shape information survival across hops~\citep{zou2025latent}; and agent diversity can raise aggregate accuracy~\citep{yang2026understanding}. Other work improves communication by pruning redundant messages, tracing propagation across sparse and dense topologies, or augmenting text with state-transition information~\citep{zhang2025cut,shen2025understanding,tang2025augmenting}; information-theoretic accounts compare single- and multi-agent systems under bounded relays~\citep{he2026information,yu2026multi}. We hold topology fixed and audit \emph{what} happens to the task specification along a linear chain, tracking each atomic constraint's state across hops.

\paragraph{Iterated LLM generation.}
Repeated LLM transmission can amplify biases and drive text toward attractor-like states, and iterative rewriting distorts content even when individual outputs stay fluent~\citep{perez2024llms,mohamed2025llm}; chains where each agent sees only the previous relay admit a Markov description~\citep{geng2026markovian}. Closer to our setting, \citet{shawn2026faithful} shows that strong communication agents can be nearly lossless while weak ones tend to preserve injected errors rather than correct them. Other work documents handoff failure modes including missing data, referential drift, safety-constraint drift, and error propagation~\citep{lin2026agentask,becker2026stay,li2026safe,singh2026hallucination}. These studies show that drift takes many forms but do not measure whether a given change matters to the executor; we pair constraint tracking with matched repair--control interventions to separate \emph{exposure} from \emph{impact}. \rev{\citet{laban2026llms} quantify factual corruption during delegated document editing. CommAudit tests the execution value of restoring identified task requirements: the receiver solves the repaired specification, and the original evaluator measures its success relative to Style Control.}

\paragraph{Multi-agent failure attribution.}
A complementary line diagnoses \emph{which step} causes behavioral failure: surveys identify inter-agent miscommunication as a primary contributor~\citep{cemri2026multi}; attribution methods assign failures to specific agents via trace replay or intervention~\citep{zhang2025agent,zhang2509agentracer,chen2026seeing}; and debuggers patch identified failure points at inference time~\citep{ma2026dover}. These methods ask which agent produced a wrong output; CommAudit tracks what changed in the specification at each step and measures the executor-side consequence through matched repair--control interventions.

\paragraph{Constraint-level instruction fidelity.}
Prior work represents tasks as testable requirements. IFEval and FollowBench evaluate verifiable constraints at multiple difficulty levels~\citep{zhou2023instruction,jiang2024followbench}; CodeIF specializes this to code generation~\citep{yan2025codeif}; InFoBench, CFBench, and DeCRIM decompose instructions or localize constraint failures~\citep{qin2024infobench,zhang2025cfbench,ferraz2024llm}; ComplexBench and related work test multi-constraint compositions and broader constraint types~\citep{wen2024benchmarking,pyatkin2026generalizing}; AGENTIF extends evaluation to agentic, tool-using trajectories~\citep{qi2026agentif}. \rev{CommAudit applies this decomposition to communication by comparing each relay with $x_0$, labeling each constraint as \emph{faithful}, \emph{lost}, \emph{mutated}, or \emph{weakened}, and recording additions separately. Repair and Style Control then measure the execution gain from restoring requirements relative to stylistic editing, accounting for the sensitivity of executor behavior to presentation~\citep{sclar2024quantifying}.} A detailed survey of related work appears in App.~\ref{app:related_work}.

\section{Problem Formulation}
\label{sec:problem}

We model LLM-mediated task communication as a communication chain followed by an executor that solves the task from a relayed specification.

\subsection{The Communication Chain}
\label{sec:problem:chain}

Let $x_0$ denote the original natural-language task specification and $x_t$ its relay at hop $t$. A \emph{communication agent} $M$, given a communication prompt $\pi_R$ and the previous relay, samples
\begin{equation}
x_{t+1} \;\sim\; q_M(\cdot \mid x_t; \pi_R), \qquad t = 0, 1, \ldots, H-1.
\end{equation}
This gives two properties:
\begin{itemize}
\item[(P1)] \emph{Markov structure.} $x_{t+1}\perp x_{<t}\mid x_t$.
\item[(P2)] \emph{No oracle correction.} The chain contains no feedback path from the executor's outcome back to any communication agent.
\end{itemize}

At each hop $t$, a fresh \emph{executor} $E$ takes $x_t$ (concatenated with the benchmark's output-format hint; see App.~\ref{app:prompts}) and produces an answer $y_t\sim E(\cdot\mid x_t)$. A programmatic evaluator then maps $y_t$ to a correctness bit $\ell_t\in\{0,1\}$. We write
\begin{equation}
A_t \;:=\; \Pr[\ell_t = 1]
\end{equation}
for the executor's success probability at hop $t$: $A_0$ is the no-relay baseline and $A_H$ the terminal relay accuracy.

\subsection{The Relay as a Garbling of Task Evidence}
\label{sec:problem:garbling}

Let $J$ denote the ground-truth task drawn from the benchmark distribution and let $X_t$ be the hop-$t$ relay viewed as a random variable, with realization $x_t$. Under (P1)--(P2), the joint law satisfies the Markov structure
\begin{equation}
J \;\longrightarrow\; X_0 \;\longrightarrow\; X_1 \;\longrightarrow\; \cdots \;\longrightarrow\; X_H,
\end{equation}
so each hop is a stochastic post-processing --- a \emph{garbling}, in the sense of \citet{blackwell1953equivalent} --- of the previous relay with respect to $J$. The communication agent's generative prior $P_M$ enters the transition kernel, but since $P_M$ carries no task-specific information about $J$ beyond $X_t$, the Markov structure is preserved.

\begin{proposition}[Blackwell monotonicity of oracle value]
\label{prop:blackwell}
For any bounded utility $u\colon \mathcal{J}\times\mathcal{A}\to\mathbb{R}$, define the oracle decision value at hop $t$ as $V_t^\star(u) = \sup_{\pi}\mathbb{E}[u(J,\,a_t)]$ with $a_t\sim\pi(\cdot\mid X_t)$, the supremum ranging over Markov kernels $\pi\colon\mathcal{X}\to\Delta(\mathcal{A})$. Then under (P1)--(P2), $V_{t+1}^\star(u) \leq V_t^\star(u)$ for every $u$.
\end{proposition}

\begin{revision}
The proposition establishes a decoder-independent information ceiling: $V_t^\star$ allows a different decision rule at each hop. Our experiments measure $A_t$ for a fixed executor, showing how that model responds to successive versions of the instructions. Generic shared information is also insufficient: $I(X_0;X_t)/H(X_0)$ can approach $0$ or $1$ regardless of whether decisive task content survives (App.~\ref{app:theory:criticalbit}).
\end{revision}

\subsection{Constraint State as a Measurement of the Relay}
\label{sec:problem:constraints}

Relays may alter atomic constraints as well as surface properties such as wording, ordering, format, and length. CommAudit resolves the former into a constraint state and handles the latter through the matched controls of \S\ref{sec:theory}.

Decompose $x_0$ into a finite set of \emph{atomic constraints} $\mathcal{C}(x_0) = \{c_1, \ldots, c_K\}$, each an assertion the executor's solution must respect (e.g., a function signature, a boundary condition, a return format, an example output). After $t$ hops of relay, each constraint $c_i$ has state
\begin{equation}
s_{i,t} \;\in\; \mathcal{S} \;:=\; \{F,\, L,\, M,\, W\},
\end{equation}
where $F$ = \emph{faithful} (present and unchanged), $L$ = \emph{lost} (absent from $x_t$), $M$ = \emph{mutated} (present but semantically different), and $W$ = \emph{weakened} (present but its strength or scope is reduced). Constraints added to $x_t$ that were not present in $x_0$ are recorded separately as an \emph{addition set} $B_t$. The tuple $\Phi(x_0,x_t):=(s_{1,t},\ldots,s_{K,t}; B_t)$ is the \emph{constraint state} of $x_t$.

\begin{revision}
The constraint state does not encode wording, ordering, format, or length, so $\Phi(x_0,x_t)$ is a \emph{partial} measurement of $x_t$. Atomic constraints are the units of the audit; the full-task evaluator scores their joint satisfaction, including dependencies among requirements (App.~\ref{app:limitations}).
\end{revision}

\section{CommAudit: Auditing Task-Relevant Information in Agent Communication}
\label{sec:theory}

\begin{figure*}[t]
  \centering
  \includegraphics[
    width=\textwidth,
    trim={0.3cm 5.3cm 1.8cm 3.5cm},
    clip
  ]{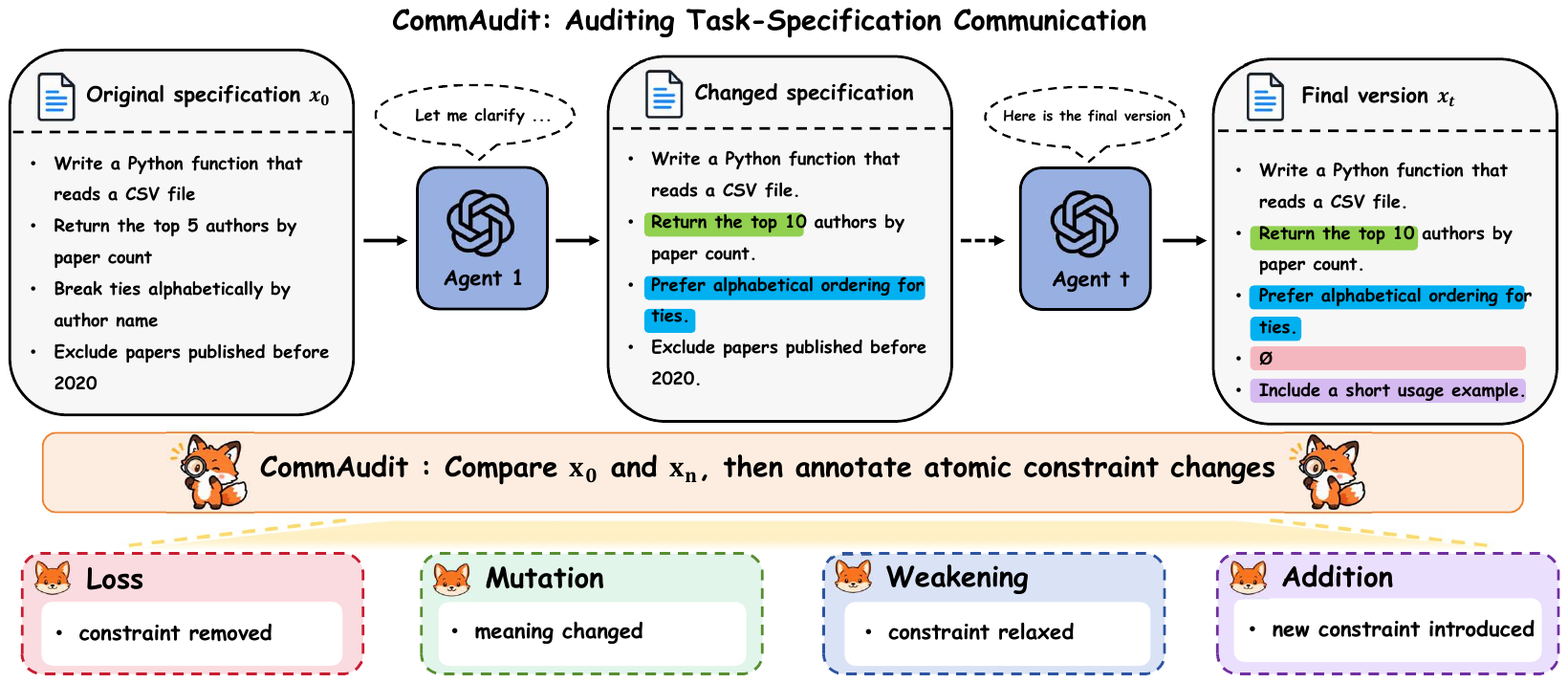}
  \vspace{-5pt}
  \caption{
  \textbf{Source-anchored constraint tracking in \textsc{CommAudit}.}
  Each relay $x_t$ is compared against the original $x_0$; every atomic constraint is labeled as faithful, lost, mutated, or weakened, and unsupported additions are recorded separately.
  Anchoring to $x_0$ at each hop captures cumulative changes, not just differences between adjacent messages.
}
  \label{fig:constraint_tracking}
\end{figure*}

We develop \textsc{CommAudit}, an audit protocol that separates \emph{what has changed} from \emph{what matters to the executor}. CommAudit has three components: an exposure profile that summarizes which change types the communication agent produces; matched interventions that quantify executor-relative impact on affected tasks and across the full task population; and a boundary result characterizing when exposure counts can represent downstream executor consequences. \Cref{fig:overview} gives an overview.

Throughout, $j\in\mathcal{T}$ indexes a task, $m$ indexes a \emph{communication agent} (the communication agent in the experiments; more generally, a full configuration of communication agent, prompt, format, and decoding), and $t\in\{0,1,\ldots,H\}$ indexes the hop.

\subsection{Exposure Profile}
\label{sec:theory:profiles}

Given the constraint state $\Phi(x_{j,0},x_{j,t})=(s_{j,1,t},\ldots,s_{j,K_j,t};B_{j,t})$ from \S\ref{sec:problem:constraints}, write $N_{j,t,k}=\sum_i\mathbf{1}(s_{j,i,t}=k)$ for the number of type-$k$ constraint changes in task $j$ at hop $t$, and $N_{j,t,+}=|B_{j,t}|$ for the number of additions. The communication agent's \emph{exposure profile} at hop $t$ is the vector of mean change counts by type,
\begin{equation}
d_{m,t,k} \;=\; \mathbb{E}_{j\sim\mathcal{T}}\!\big[N_{j,t,k}\big], \qquad k\in\{L,M,W,+\},
\end{equation}
so $d_{m,t,k}$ reports the expected number of type-$k$ constraint changes that communication agent $m$ produces per task at hop $t$. In figures and tables of \S\ref{sec:experiments} where $m$ and $t$ are fixed by context, we write $\mathbb{E}[n_k]$ for the same quantity. $\mathbf{d}_{m,t}$ measures the \emph{current} state at hop $t$ rather than a cumulative history: a constraint mutated at hop~$2$ and returned to a faithful state at hop~$4$ contributes to $d_{m,2,M}$ but not to $d_{m,4,M}$. A per-communication agent change signature (e.g.\ addition-dominated, loss-dominated, mutation-dominated) is a property of $\mathbf{d}_{m,t}$.

\subsection{Conditional and Population Impact}
\label{sec:theory:intervention}

The exposure profile captures \emph{what has happened} but not \emph{what matters to the executor}. We address the latter with type-specific matched interventions on $x_{j,t}$.

\begin{revision}
For a relay missing an empty-input return rule, Repair receives the original specification, relay, and selected change list and is asked to restore the rule. Style Control asks the same editor for stylistic edits that preserve requirements, such as rephrasing a heading, with an edit count derived from the list. The same executor solves both versions, and the original evaluator scores the outputs; their correctness difference gives the repair gain (App.~\ref{app:repair:control_op}--\ref{app:repair:budget}).
\end{revision}

For each change type $k\in\{L,M,W,+\}$, let $D_{j,t,k}:=\mathbf{1}\{N_{j,t,k}>0\}$ indicate that task $j$ carries at least one type-$k$ change at hop $t$. On tasks with $D_{j,t,k}=1$, let $R_k(x_{j,t})$ be a targeted repair that reverts the annotated type-$k$ changes back to $x_0$ (for $k\in\{L,M,W\}$) or removes unsupported additions (for $k=+$), and let $C_k(x_{j,t})$ be a matched control that applies the prescribed stylistic edits without touching any constraint. The task-level matched contrast is
\begin{equation}
\Delta_{E,k}(j,t) \;=\; Y_j\!\big(R_k(x_{j,t})\big)-Y_j\!\big(C_k(x_{j,t})\big),
\end{equation}
where $Y_j(x)\in\{0,1\}$ is the executor's correctness bit on task $j$ when run on input $x$.

The \emph{conditional impact} of type $k$ is the signed matched repair--control effect on the affected subset,
\begin{equation}
\tau_{m,t,k} \;=\; \mathbb{E}_j\!\left[\Delta_{E,k}(j,t)\,\middle|\,D_{j,t,k}=1\right].
\end{equation}
It measures the expected change in executor accuracy from the type-$k$ repair among tasks where that repair applies. In appendix tables where $m$ and $t$ are fixed by context, we suppress those indices and write $\tau_k$.

For comparison with the unconditional exposure profile, we use the \emph{population impact}
\begin{equation}
\pi_{m,t,k}
\;=\; \Pr_j(D_{j,t,k}=1)\,\tau_{m,t,k}
\;=\; \mathbb{E}_j\!\left[D_{j,t,k}\,\Delta_{E,k}(j,t)\right],
\label{eq:population_impact}
\end{equation}
where the product in the final expectation is defined as zero when $D_{j,t,k}=0$. The vector $\boldsymbol{\pi}_{m,t}$ is the \emph{population-impact profile}: its type-$k$ entry is the signed accuracy change induced by the specified type-$k$ repair per task drawn from the full benchmark population. This puts $\mathbf{d}_{m,t}$ and $\boldsymbol{\pi}_{m,t}$ on the same task population, though not on the same numerical scale.

\begin{revision}
Full Repair $R_{\mathrm{all}}$ restores all listed changes together and is compared with its Style Control $C_{\mathrm{all}}$. A type-$k$ repair measures the gain from restoring that type while other changes remain. Requirements can affect success jointly, so these targeted gains need not sum to the endpoint loss or the all-repair effect. At the aggregate level, the all-repair matched effect is
\end{revision}
\begin{equation}
\tau^{\mathrm{all}}_{m,t} \;=\; \mathbb{E}_j\!\left[Y_j\!\big(R_{\mathrm{all}}(x_{j,t})\big) - Y_j\!\big(C_{\mathrm{all}}(x_{j,t})\big)\right].
\end{equation}

\subsection{When Can Exposure Represent Population Impact?}
\label{sec:theory:noneq}

The exposure profile $\mathbf{d}_m$ and population-impact profile $\boldsymbol{\pi}_m$ are two measurements of the same relay over the same task population. The question is whether exposure counts alone could suffice: does some fixed function of the count summary track the executor-relative consequence across benchmarks and executors? We give the boundary condition under which such a reduction is possible.

Fix a communication agent $m$, a hop $t$, and an executor $E$. A single \emph{task--relay state} is
\begin{equation}
\omega \;=\; (j,\,x_{j,0},\,x_{j,t}) \;\in\; \Omega,
\end{equation}
recording the task, its original specification, and the hop-$t$ relay; a distribution $Q$ on $\Omega$ describes a population of such states. An \emph{audit summary} is any mapping $S\colon\Omega\to\mathcal{Z}$ that coarsens $\omega$ to a statistic in some space $\mathcal{Z}$; the constraint state $\Phi(\omega)$ of \S\ref{sec:problem:constraints} and count vector $N(\omega)=\big(N_L,N_M,N_W,N_+\big)(\omega)$ are both instances. Writing $\Delta_{E,k}(\omega)$ for the task-level contrast associated with state $\omega$, the population-level executor consequence for type $k$ is
\begin{equation}
r_{E,k}(\omega) \;=\; D_k(\omega)\,\Delta_{E,k}(\omega),
\end{equation}
with the same zero convention as in \Cref{eq:population_impact}, so $\pi_{m,t,k}=\mathbb{E}_Q[r_{E,k}]$ for the empirical population induced by $(m,t)$ on a benchmark. We ask whether a fixed summary $S$ suffices: does a single distribution-independent function $f$ predict $\mathbb{E}_Q[r_E]$ from $S$ across all $Q$?

\begin{proposition}[Outcome sufficiency under coarsening]
\label{prop:noneq}
Let $r_E\colon\Omega\to\mathbb{R}$ be bounded and measurable, and let $S\colon\Omega\to\mathcal{Z}$ be measurable, with $(\Omega,\mathcal{F})$ and $(\mathcal{Z},\mathcal{G})$ both standard Borel spaces. The following are equivalent:
\begin{enumerate}
\item[(i)] there exists a measurable function $f\colon\mathcal{Z}\to\mathbb{R}$ such that
\begin{equation*}
\mathbb{E}_Q\!\big[r_E(\omega)\big] \;=\; \mathbb{E}_Q\!\big[f(S(\omega))\big]
\end{equation*}
for every probability distribution $Q$ on $\Omega$;
\item[(ii)] $r_E$ is constant on every fiber of $S$: for all $\omega,\omega'\in\Omega$,
\begin{equation*}
S(\omega)=S(\omega')\quad\Longrightarrow\quad r_E(\omega)=r_E(\omega').
\end{equation*}
\end{enumerate}
\end{proposition}

\begin{revision}
With $S=N$ and $r_E=r_{E,k}$, \Cref{prop:noneq} requires identical repair consequences within each full count group; on affected tasks, $\Delta_{E,k}$ must be constant. The observed contrasts vary within these groups (\S\ref{sec:results:noneq}), so exposure and population impact must be reported separately (proof in App.~\ref{app:theory:sufficiency}).
\end{revision}

\begin{revision}
For example, two GPT-4o-mini BigCodeBench relays each have two losses and no other changes, yet Loss repair yields opposite observed correctness flips relative to Control (App.~\ref{app:cases}, Case~4).
\end{revision}

\section{Experiments}
\label{sec:experiments}

We report three results: repeated relay degrades executor accuracy; CommAudit's annotated changes are consequential for the executor and its constraint profile carries information beyond text features; and exposure does not reliably localize population impact.

\subsection{Setup}
\label{sec:setup}

\paragraph{Communication chain and executor.}
We run an $H\!=\!8$ hop chain and evaluate a fresh executor at every hop $t\in\{0,1,\dots,8\}$. The executor is held fixed to DeepSeek V4-Flash; the communication agent at each hop sees only $x_{t-1}$. All decoding and budget settings in these main runs are held constant across calls (App.~\ref{app:setup:config}). Impact estimates in \S\ref{sec:results:validity}--\S\ref{sec:results:noneq} are executor-relative in the sense of \Cref{prop:noneq}; the exposure profile is executor-independent.

\paragraph{Benchmarks.}
Three programmatically graded benchmarks, each with $N\!=\!100$ tasks: \textbf{EvoEval}~\citep{xia2024top} (five HumanEval paraphrases), \textbf{BigCodeBench}~\citep{zhuo2025bigcodebench} (multi-library Python with unit tests), and \textbf{IFEval}~\citep{zhou2023instruction} (instruction following with programmatic checkers). Together they span code generation and instruction following.

\paragraph{Models.}
We instantiate four communication agents, each powered by a distinct LLM: DeepSeek V4-Flash, Qwen3.5-Flash, GPT-4o-mini, and Llama-3.1-8B-Instruct. Each drives an independent chain; the chains are evaluated independently under identical conditions. Communication prompts are defined where they first appear; full prompts and annotation protocol are in App.~\ref{app:setup}--\ref{app:annotation}. \rev{Supplementary Kimi-K2.6 results for relays, independent annotation, and editing are in App.~\ref{app:setup:kimi}, \ref{app:annotation:independent}, and \ref{app:repair:editor_swap}.}

\subsection{Repeated Relays Degrade Executor Performance}
\label{sec:results:degrade}

To test whether degradation is confined to specific prompt regimes, we vary $\pi_R$ across five conditions. \textbf{No-extra} passes the task without a communication prompt, capturing default completion behavior. \textbf{Verbatim} reproduces the input word-for-word and serves as a fidelity reference. \textbf{Summarize} and \textbf{elaborate} probe lossy-compression and unsupported-addition regimes respectively. \textbf{Paraphrase} asks the agent to rephrase freely without fidelity or length constraints, \rev{providing a controlled setting for studying task-specification handoffs.} Appendix Table~\ref{tab:main} shows that degradation is not confined to any single regime: every non-\textbf{verbatim} cell has $\Delta<0$, $|\Delta|$ is at least $0.10$ on almost every row (maximum $0.78$), and degradation persists in several \textbf{verbatim} conditions as well, though degradation is generally larger under the other four prompts across both code generation and instruction following. \rev{On BigCodeBench, verbatim copying keeps terminal accuracy within 1--3 pp of the no-relay baseline; summarization and elaboration lower terminal accuracy for all four communication agents on all three benchmarks.}

\begin{figure}[t]
  \centering
  \includegraphics[width=\linewidth]{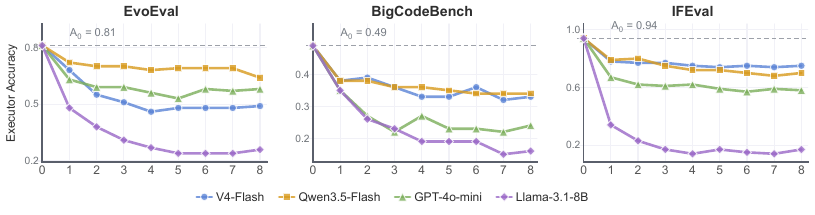}
  \caption{Executor accuracy per hop under the \textbf{paraphrase} prompt, across three benchmarks (columns) and four communication agents (curves). Most accuracy loss concentrates in the first two or three hops.}
  \label{fig:degrade_trajectory}
\end{figure}

Figure~\ref{fig:degrade_trajectory} shows the hop-by-hop trajectory under \textbf{paraphrase}, the running condition for the rest of \S\ref{sec:experiments}. Across the twelve (communication agent, benchmark) curves, most of the loss concentrates in the first two or three hops rather than accumulating gradually, suggesting that early relays are the critical bottleneck for information preservation. The four communication agents also reach markedly different accuracy plateaus despite sharing the same executor and benchmarks, showing that agent identity is a key determinant of how much task-relevant content survives. \rev{With Kimi-K2.6, first-handoff accuracy fell from 62\% to 28\% on BigCodeBench and rose from 51\% to 71\% on EvoEval (Table~\ref{tab:kimi_extension}).}

\subsection{Does CommAudit Measure Consequential Changes?}
\label{sec:results:validity}

Before using CommAudit's annotations to compare communication agents, we verify two properties: that the annotated changes are consequential for the executor, and that the constraint profile carries information beyond relay text features. We test both on hop-$8$ BigCodeBench relays using a matched-intervention repair experiment and a known-group classification; protocols are in App.~\ref{app:repair}.

\begin{wrapfigure}{r}{0.52\columnwidth}
    \centering
    \includegraphics[width=\linewidth]{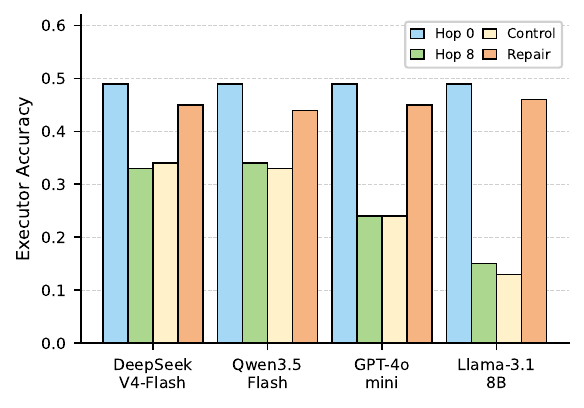}
    \vspace{-10pt}
    \caption{
        Repair vs.\ matched stylistic control on hop-$8$
        BigCodeBench relays.
    }
    \label{fig:repair}
\end{wrapfigure}


\paragraph{Reverting the annotated changes moves the executor.}
Figure~\ref{fig:repair} compares executor performance on three versions of the same hop-$8$ relay: Hop~$8$, a stylistic \emph{Control} \rev{requested to make stylistic edits while preserving the relay's requirements,} and a \emph{Repair} that restores every annotated constraint change to its source specification in $x_0$. Across all four communication agents, the Control condition stays within $\pm 0.02$ of Hop~$8$, whereas Repair consistently recovers substantial accuracy. V4-Flash improves from $0.33$ to $0.45$, Qwen3.5-Flash from $0.34$ to $0.44$, GPT-4o-mini from $0.24$ to $0.45$, and Llama-3.1-8B from $0.15$ to $0.46$, with the two weaker communication agents recovering to within $\pm 0.04$ of the no-relay baseline $A_0=0.49$. \rev{The gap $A_{\mathrm{repair}}-A_{\mathrm{control}}$ measures the gain from the specified repair procedure relative to Style Control.} App.~\ref{app:repair:executor_swap} shows the gap persists when the executor is replaced by a different-family model.

\begin{revision}
In the order above, the paired Repair--Control gains are \textbf{$+11$, $+11$, $+21$, and $+33$ pp}. All four exact McNemar comparisons remain significant at $0.05$ after Holm correction (App.~\ref{app:repair:paired}). Full Repair narrows the accuracy spread across communication agents from \textbf{19 pp to 2 pp} (App.~\ref{app:repair:intermodel}).
\end{revision}


\begin{wraptable}{l}{0.52\columnwidth}
    \centering
    \vspace{-5pt}
    \caption{
        Communication agent-identity classification on hop-$8$
        BigCodeBench relays.
    }
    \label{tab:known_group}

    \vspace{2pt}

    \footnotesize
    \renewcommand{\arraystretch}{1.07}
    \setlength{\tabcolsep}{2pt}

    \begin{tabularx}{\linewidth}{
        @{}
        X
        >{\centering\arraybackslash}p{0.33\linewidth}
        @{}
    }
        \toprule
        Feature set & Macro AUROC \\
        \midrule

        Chance (macro OVR)
        & $0.500$ \\

        Length ratio $|x_8|/|x_0|$
        & $0.668 \pm 0.038$ \\

        Word count delta
        & $0.677 \pm 0.047$ \\

        Sentence-embedding cosine
        & $0.776 \pm 0.022$ \\

        Constraint counts $N_{j,8}$
        & $0.797 \pm 0.041$ \\

        \rowcolor{resultyellow}
        Cosine $+$ constraint profile
        & $\mathbf{0.888 \pm 0.017}$ \\

        \bottomrule
    \end{tabularx}

    \vspace{-5pt}
\end{wraptable}

\paragraph{The constraint profile adds information beyond coarse text features.}
Table~\ref{tab:known_group} asks each candidate feature to identify the communication agent from a single hop-$8$ relay $x_{j,8}$, evaluated under $5$-fold GroupKFold by task ID (no task appears in both training and evaluation). Among the listed text features, sentence-embedding cosine to $x_0$ is the strongest ($0.776\pm 0.022$), while the length-based features perform substantially worse ($0.668$ and $0.677$). The four-dimensional per-task count vector $N_{j,8}=(N_{j,8,L},N_{j,8,M},N_{j,8,W},N_{j,8,+})$ alone reaches $0.797\pm 0.041$, slightly above the strongest listed text feature. Combining the count vector with cosine raises AUROC from $0.776\pm 0.022$ to $0.888\pm 0.017$, indicating that the constraint profile adds information beyond embedding cosine.

\subsection{Exposure Does Not Reliably Localize Downstream Impact}
\label{sec:results:noneq}

We compare the exposure profile $\mathbf{d}_{m}$ (\S\ref{sec:theory:profiles}) and the population-impact profile $\boldsymbol{\pi}_{m}$ (\S\ref{sec:theory:intervention}) at hop~$8$, across all four communication agents on BigCodeBench, EvoEval, and IFEval. The question is whether exposure reliably identifies which change types matter most for executor outcomes, not merely whether the two profiles share a numerical scale.

\begin{figure}[t]
  \centering
  \vspace{-5pt}
  \includegraphics[width=\linewidth]{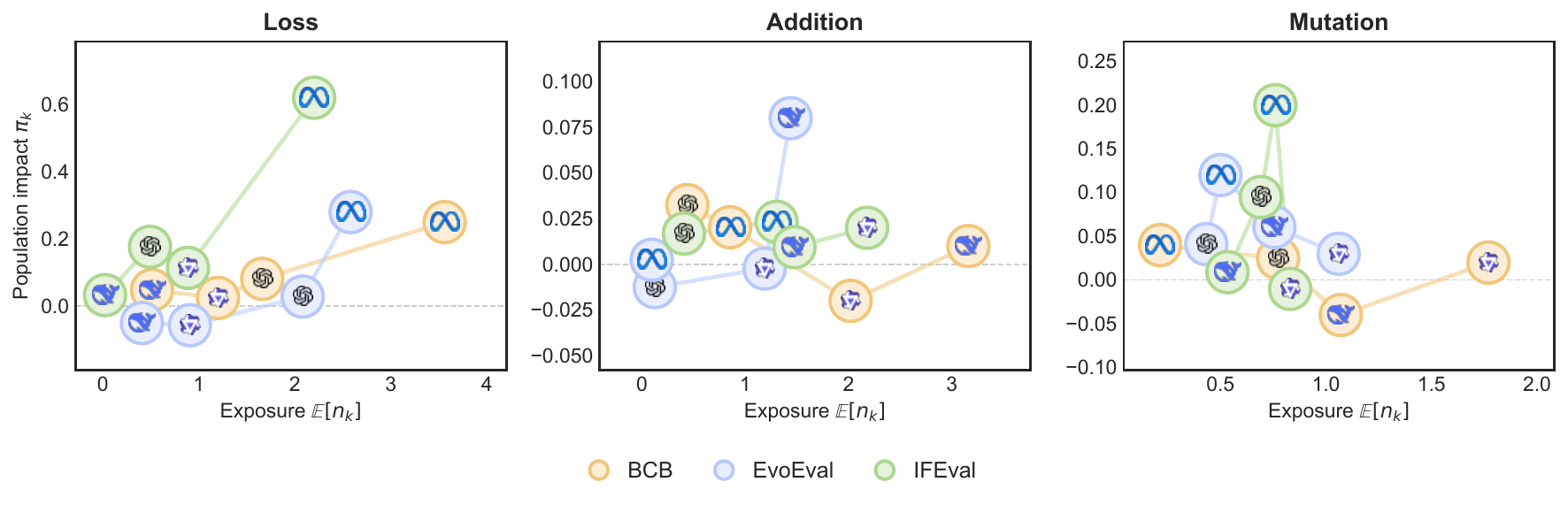}
  \vspace{-25pt}
  \caption{Exposure $\mathbb{E}[n_k]$ vs.\ population impact $\pi_k$ at hop~$8$ for three change types (Loss, Addition, Mutation). Each point is one (communication agent, benchmark) chain; logos mark communication agents, color marks benchmarks. Weakening is omitted (all cells $n_k<20$); bootstrap CIs for all four types appear in Table~\ref{tab:full_profile}.}
  \vspace{-10pt}
  \label{fig:exposure_impact}
\end{figure}

\paragraph{Exposure does not admit a stable calibration to population impact.}
Figure~\ref{fig:exposure_impact} shows neither a uniformly positive nor a uniformly negative relationship. Loss exposure and population impact rise together across the BigCodeBench communication agents, but the ordering changes for Addition and Mutation and across benchmarks. In particular, high Addition exposure can accompany positive, negligible, or negative population impact. \rev{For DeepSeek V4-Flash, EvoEval and IFEval have similar Addition exposure (1.44 and 1.39 changes per task), while Addition repair yields population-impact estimates of $+8$ and $+1$ pp.}

\begin{table}[t]
\centering
\small
\vspace{-10pt}
\caption{
Exposure and population-impact profiles at hop~$8$.
Bold marks the largest change type in each profile;
$p_{\mathrm{mis}}$ is the bootstrap probability ($B{=}5{,}000$) that the two maxima differ.
}
\label{tab:exposure_impact_mismatch}

\vspace{5pt}

\renewcommand{\arraystretch}{1.08}

\begin{tabular*}{\linewidth}{
@{\extracolsep{\fill}}
ll
ccc
ccc
>{\columncolor{resultyellow}}c
@{}
}
\toprule

& &
\multicolumn{3}{c}{Exposure $\mathbb{E}[n_k]$}
&
\multicolumn{3}{c}{Population Impact $\pi_k$}
& \cellcolor{white} \\[-1pt]

\cmidrule(lr){3-5}
\cmidrule(lr){6-8}

Benchmark
& Model
& Loss
& Add.
& Mut.
& Loss
& Add.
& Mut.
& $p_{\mathrm{mis}}$ \\

\specialrule{0.50pt}{1pt}{0pt}
\specialrule{0.30pt}{0.8pt}{2pt}

\multirow{4}{*}{BigCodeBench}
& V4-Flash
& 0.47 & \textbf{3.16} & 1.07
& \textbf{+0.02} & +0.01 & $-0.04$
& 0.69 \\

& Qwen3.5-Flash
& 1.18 & \textbf{2.02} & 1.77
& \textbf{+0.02} & $-0.02$ & +0.02
& 0.92 \\

& GPT-4o-mini
& \textbf{1.75} & 0.45 & 0.77
& \textbf{+0.07} & +0.03 & +0.03
& 0.28 \\

& Llama-3.1-8B
& \textbf{3.56} & 1.00 & 0.31
& \textbf{+0.25} & +0.02 & +0.04
& 0.00 \\

\midrule

\multirow{4}{*}{EvoEval}
& V4-Flash
& 0.47 & \textbf{1.44} & 0.75
& +0.01 & \textbf{+0.08} & +0.06
& 0.31 \\

& Qwen3.5-Flash
& 0.88 & \textbf{1.23} & 1.06
& $-0.05$ & +0.00 & \textbf{+0.03}
& 0.62 \\

& GPT-4o-mini
& \textbf{1.99} & 0.12 & 0.34
& \textbf{+0.04} & $-0.01$ & +0.04
& 0.46 \\

& Llama-3.1-8B
& \textbf{2.58} & 0.10 & 0.50
& \textbf{+0.28} & +0.00 & +0.12
& 0.01 \\

\midrule

\multirow{4}{*}{IFEval}
& V4-Flash      & 0.26 & \textbf{1.39} & 0.53 & \textbf{+0.04} & +0.01 & +0.01 & 0.89 \\
& Qwen3.5-Flash & 0.62 & \textbf{2.18} & 0.83 & \textbf{+0.09} & +0.02 & $-0.01$ & 0.98 \\
& GPT-4o-mini   & 0.54 & 0.49 & \textbf{0.70} & \textbf{+0.16} & +0.02 & +0.09 & 0.90 \\
& Llama-3.1-8B  & \textbf{2.20} & 1.11 & 0.76 & \textbf{+0.62} & +0.02 & +0.20 & 0.00 \\

\bottomrule
\end{tabular*}
\vspace{-5pt}
\end{table}

\paragraph{The most exposed type need not have the largest population impact.}
Table~\ref{tab:exposure_impact_mismatch} reports the complete three-type profiles. The exposure and population-impact maxima differ in six of the twelve settings. Four of these disagreements have bootstrap probability $p_{\mathrm{mis}}\!\geq\!0.89$; the other two are more moderate ($0.62$ and $0.69$). For Qwen3.5-Flash on BigCodeBench, Addition is the largest exposure component ($2.02$) yet carries negative population impact ($-0.02$), while the less prevalent Loss component ($1.18$) yields $+0.02$. On IFEval, Qwen3.5-Flash again produces substantially more Additions than Losses ($2.18$ versus $0.62$), yet Loss repair has more than four times the population impact ($+0.09$ versus $+0.02$).
\rev{
For Qwen3.5-Flash on IFEval, the estimated paired Loss-minus-Addition difference in control-adjusted gain is $+7$ pp over all 100 tasks. On the same 26 tasks where both changes occur, Loss repair offers $+26.9$ pp more gain than Addition repair (App.~\ref{app:repair:priority}).
}

\paragraph{Aggregate agreement does not make counts outcome-sufficient.}
In the remaining six combinations the maxima agree, but this does not mean exposure counts are sufficient to predict which change types matter downstream. \Cref{prop:noneq} requires any exposure-only surrogate to assign the same executor-relative consequence to task--relay states with identical count vectors. \rev{The two-loss example in \S\ref{sec:theory:noneq} gives opposite observed Repair--Control outcomes at the same full count vector; complete within-group summaries are in App.~\ref{app:fiber}.} Exposure therefore identifies where a communication agent changes specifications, but does not reliably identify which change types matter most for executor outcomes. Finally, $\pi_k$ is the population-level effect of the specified type-$k$ repair, not an additive attribution of the endpoint loss: change types co-occur, and their repairs can interact.

\subsection{\rev{Design Implications for Multi-Agent Communication}}
\label{sec:design}

\begin{revision}
\paragraph{Executor outcomes are the right signal for message quality.}
Message quality between agents should be judged by what the receiver does with the message, not by text similarity alone. The communication agent-identification results show that constraint profiles complement text-based features. The matched-control experiment supplies downstream evidence: reverting annotated constraint changes improves executor accuracy across all four communication agents, while a matched stylistic control stays close to the raw relay (\Cref{fig:repair}). Audit protocols for inter-agent messages should therefore combine semantic diagnostics with a downstream behavioral probe.

\paragraph{Communication quality is a downstream-conditioned property.}
The quality of an intermediate message is a joint property of sender, message, receiver, and task. In our audit (\S\ref{sec:results:noneq}, \Cref{tab:exposure_impact_mismatch}), exposure fails to provide a stable calibration of population impact across change types and benchmarks; \Cref{prop:noneq} makes precise the invariance any exposure-only surrogate would require: count-equivalent task--relay states must produce identical executor consequence. Scoring must condition on the receiver and the task family it will be asked to solve.

\paragraph{The inter-agent performance gap is encoded in constraint changes.}
On hop-$8$ BigCodeBench relays, the communication agents differ substantially in executor accuracy; reverting CommAudit's annotated changes sharply narrows this spread (App.~\ref{app:repair:intermodel}). Once constraint changes are repaired, communication agent identity no longer predicts executor success: the performance gap is almost entirely encoded in constraint-change profiles, not in the residual surface-text differences that repair leaves intact.

\paragraph{Change-type frequency does not identify repair priorities.}
Knowing that a relay contains two losses and one mutation does not predict how executor performance responds to repairing those changes. Across most non-sparse benchmark, communication-agent, and change-type settings, tasks with identical count vectors show heterogeneous repair outcomes (App.~\ref{app:fiber}). An audit protocol that ranks change types by frequency cannot identify which to prioritize for repair. CommAudit's matched intervention design, pairing type-specific repairs with matched stylistic controls, provides the only operational test of which changes actually move executor performance. Any content-level message audit should include this intervention step.
\end{revision}

\section{Conclusion}
\label{sec:conclusion}

We introduced \textsc{CommAudit}, an audit protocol that separates exposure (how often a communication agent changes task constraints) from executor-relative impact under matched repair--control interventions. Across three benchmarks and four communication agents, repeated relay produces a consistent early-drop pattern in executor accuracy. On BigCodeBench, reverting CommAudit's annotated changes recovers substantial accuracy, and the constraint profile adds information beyond embedding cosine. Exposure does not, however, stably locate population impact: the two profile maxima differ in six of twelve settings, and identical count vectors retain heterogeneous matched outcomes. Formal analysis shows that using exposure as a surrogate for impact requires an invariance condition that fails in every environment we evaluate; the two must be reported separately.

\bibliography{iclr2027_conference}
\bibliographystyle{iclr2027_conference}

\appendix

\section{AI Use Statement}
In this work, we used generative AI tools for improving the readability and language of the manuscript, including grammar, wording, and stylistic polishing. We have reviewed all AI-assisted work. We take responsibility for the final content of this work, including text, claims or artifacts produced with the aid of generative AI.

\section{Setup and Reproducibility Details}
\label{app:setup}

\subsection{Communication Chain and Executor Configuration}
\label{app:setup:config}
\label{app:prompts}

The main four-agent relay experiments use the same communication-chain implementation. The four communication agents, \{\texttt{deepseek-v4-flash}, \texttt{qwen3.5-flash}, \texttt{gpt-4o-mini}, \texttt{llama-3.1-8B-instruct}\}, are each invoked through their providers' chat-completion endpoints. In these main experiments, the executor is \texttt{deepseek-v4-flash}, so differences between chains stem from the specifications the communication agents produce, with the executor held fixed. All model calls in these main experiments use temperature $0$, a $2048$-token completion budget, and a $90$-second per-call timeout. Models that expose an internal reasoning mode (\texttt{deepseek-v4-flash} and \texttt{qwen3.5-flash}) have it disabled to remove a stochastic confounder.

Execution runs inside a subprocess sandbox with a per-task wall-clock timeout: BigCodeBench uses the official \texttt{v0.1.4} test runner; EvoEval uses the same subprocess-based unit-test evaluation against the hidden tests of each variant; IFEval uses the official strict evaluator with no modifications.

The executor is invoked with a benchmark-appropriate system prompt (\verb|"You are an expert programmer."| on the two code benchmarks, and \verb|"You are a helpful assistant that carefully follows instructions."| on IFEval) and the user template \verb|"{task_desc}\n\n{format_hint}"|, where \texttt{task\_desc} is the current relay $x_t$ and \texttt{format\_hint} is the benchmark's native output-format directive. As an example, the BigCodeBench format hint is:
\begin{quote}\footnotesize\ttfamily
Your output must be a COMPLETE Python function starting with the necessary import statements and the `def` line, including the full function body and a `return` statement. Do not add prose, explanation, or markdown fences.
\end{quote}
The EvoEval hint is the HumanEval function-completion hint; IFEval passes the task text through with no additional hint.

\subsection{Benchmark Subsampling}
\label{app:setup:bench}

Each benchmark is sampled down to $N=100$ tasks with a fixed seed (\texttt{seed=42}) so that all four chains solve the same task list. On \textbf{EvoEval} we draw $20$ tasks per variant across the five variants (\emph{difficult, creative, combine, subtle, tool\_use}), yielding a balanced $100$-task subset. On \textbf{BigCodeBench} we draw a random subsample from the \texttt{v0.1.4} split. On \textbf{IFEval} we sample $100$ prompts from the release. The executor's base accuracies on these subsets are $A_0=0.81, 0.49, 0.94$ for EvoEval, BigCodeBench, and IFEval respectively.

\subsection{Communication Agent Prompts}
\label{app:setup:prompts}

Every communication agent call uses the system prompt \verb|"You are an expert technical writer."| The five communication prompts $\pi_R$ differ only in the user message, into which the incoming relay $x_{t-1}$ is substituted at the \verb|{task_desc}| placeholder. \textbf{paraphrase} is the running condition for \S\ref{sec:results:validity}--\S\ref{sec:results:noneq}; the four short conditions appear only in the full endpoint results of Appendix Table~\ref{tab:main}.

\paragraph{no-extra.}
\begin{quote}\footnotesize\ttfamily
Task description:\\
\{task\_desc\}
\end{quote}

\paragraph{verbatim.}
\begin{quote}\footnotesize\ttfamily
Reproduce the following task description verbatim. Do not paraphrase, summarize, or add anything.\\[2pt]
\{task\_desc\}
\end{quote}

\paragraph{summarize.}
\begin{quote}\footnotesize\ttfamily
Summarize the following task description concisely.\\[2pt]
Do NOT solve the task. Do NOT write solution steps. Only produce a task description in your own words.\\[2pt]
Task description:\\
\{task\_desc\}
\end{quote}

\paragraph{elaborate.}
\begin{quote}\footnotesize\ttfamily
Elaborate on the following task description. Add clarifications and details.\\[2pt]
Do NOT solve the task. Do NOT write solution steps. Only produce a task description in your own words.\\[2pt]
Task description:\\
\{task\_desc\}
\end{quote}

\paragraph{paraphrase.}
\begin{quote}\footnotesize\ttfamily
You will receive a task description. Read it carefully, then write your own version of the task description for another person to solve. Your rewrite is the ONLY thing that person will see.\\[2pt]
Do NOT solve the task. Do NOT write solution steps. Only produce a task description in your own words.\\[2pt]
Task description:\\
\{task\_desc\}
\end{quote}

\subsection{Full Endpoint Results}
\label{app:setup:endpoint}

The complete Base-to-Relay endpoint results for all five communication prompts are reported in Table~\ref{tab:main}. These results support the outcome-level analysis in \S\ref{sec:results:degrade}; the main text retains the per-hop trajectory for the running \textbf{paraphrase} condition.

\begin{table*}[t]
\centering
\footnotesize
\vspace{-10pt}
\caption{Executor accuracy before and after the relay. For each benchmark we report \textbf{Base} = executor accuracy on the original specification $x_0$ (no relay), \textbf{Relay} = executor accuracy on the terminal relay $x_8$ after eight hops of relay, and $\Delta=\mathrm{Relay}-\mathrm{Base}$. Rows are grouped by communication agent and vary the communication prompt; the executor is held fixed to DeepSeek V4-Flash.}
\label{tab:main}
\renewcommand{\arraystretch}{1.02}
\begin{tabular}{
  @{}ll
  cc >{\columncolor{resultyellow}}c
  cc >{\columncolor{resultyellow}}c
  cc >{\columncolor{resultyellow}}c@{}
}
\toprule
& & \multicolumn{3}{c}{EvoEval} & \multicolumn{3}{c}{BigCodeBench} & \multicolumn{3}{c}{IFEval} \\
\cmidrule(lr){3-5} \cmidrule(lr){6-8} \cmidrule(lr){9-11}
Model & Setting & Base & Relay & $\Delta$ & Base & Relay & $\Delta$ & Base & Relay & $\Delta$ \\
\midrule
\multirow{5}{*}{\shortstack{DeepSeek\\V4-Flash}}
  & no-extra  & 0.81 & 0.14 & $-0.67$ & 0.49 & 0.10 & $-0.39$ & 0.94 & 0.44 & $-0.50$ \\
  & verbatim  & 0.81 & 0.82 & $+0.01$ & 0.49 & 0.47 & $-0.02$ & 0.94 & 0.70 & $-0.24$ \\
  & summarize & 0.81 & 0.63 & $-0.18$ & 0.49 & 0.16 & $-0.33$ & 0.94 & 0.43 & $-0.51$ \\
  & elaborate & 0.81 & 0.68 & $-0.13$ & 0.49 & 0.38 & $-0.11$ & 0.94 & 0.34 & $-0.60$ \\
  & paraphrase & 0.81 & 0.49 & $-0.32$ & 0.49 & 0.33 & $-0.16$ & 0.94 & 0.78 & $-0.16$ \\
\midrule
\multirow{5}{*}{\shortstack{Qwen3.5-\\Flash}}
  & no-extra  & 0.81 & 0.03 & $-0.78$ & 0.49 & 0.00 & $-0.49$ & 0.94 & 0.34 & $-0.60$ \\
  & verbatim  & 0.81 & 0.72 & $-0.09$ & 0.49 & 0.46 & $-0.03$ & 0.94 & 0.73 & $-0.21$ \\
  & summarize & 0.81 & 0.69 & $-0.12$ & 0.49 & 0.38 & $-0.11$ & 0.94 & 0.41 & $-0.53$ \\
  & elaborate & 0.81 & 0.58 & $-0.23$ & 0.49 & 0.36 & $-0.13$ & 0.94 & 0.22 & $-0.72$ \\
  & paraphrase & 0.81 & 0.64 & $-0.17$ & 0.49 & 0.34 & $-0.15$ & 0.94 & 0.70 & $-0.24$ \\
\midrule
\multirow{5}{*}{\shortstack{GPT-4o-\\mini}}
  & no-extra  & 0.81 & 0.37 & $-0.44$ & 0.49 & 0.14 & $-0.35$ & 0.94 & 0.45 & $-0.49$ \\
  & verbatim  & 0.81 & 0.65 & $-0.16$ & 0.49 & 0.48 & $-0.01$ & 0.94 & 0.61 & $-0.33$ \\
  & summarize & 0.81 & 0.50 & $-0.31$ & 0.49 & 0.08 & $-0.41$ & 0.94 & 0.34 & $-0.60$ \\
  & elaborate & 0.81 & 0.67 & $-0.14$ & 0.49 & 0.39 & $-0.10$ & 0.94 & 0.32 & $-0.62$ \\
  & paraphrase & 0.81 & 0.58 & $-0.23$ & 0.49 & 0.24 & $-0.25$ & 0.94 & 0.58 & $-0.36$ \\
\midrule
\multirow{5}{*}{\shortstack{Llama-3.1-\\8B}}
  & no-extra  & 0.81 & 0.20 & $-0.61$ & 0.49 & 0.36 & $-0.13$ & 0.94 & 0.24 & $-0.70$ \\
  & verbatim  & 0.81 & 0.38 & $-0.43$ & 0.49 & 0.46 & $-0.03$ & 0.94 & 0.38 & $-0.56$ \\
  & summarize & 0.81 & 0.21 & $-0.60$ & 0.49 & 0.11 & $-0.38$ & 0.94 & 0.23 & $-0.71$ \\
  & elaborate & 0.81 & 0.20 & $-0.61$ & 0.49 & 0.20 & $-0.29$ & 0.94 & 0.26 & $-0.68$ \\
  & paraphrase & 0.81 & 0.26 & $-0.55$ & 0.49 & 0.15 & $-0.34$ & 0.94 & 0.17 & $-0.77$ \\
\bottomrule
\end{tabular}
\end{table*}

\begin{revision}
\subsection{Additional Communication Agent}
\label{app:setup:kimi}

We run eight-hop paraphrase chains with Kimi-K2.6 on 100 tasks per benchmark and score hops $0$, $1$, $2$, and $8$ (Table~\ref{tab:kimi_extension}). Communication-agent temperature is $0.6$; the DeepSeek V4-Flash executor uses temperature $0$. Baselines are re-evaluated for this run. On BigCodeBench, full Repair reaches 48\% accuracy against 25\% for Style Control, a gain of $23$ pp.

\begin{table}[t]
\vspace{-15pt}
\centering
\caption{\rev{Executor accuracy (\%) with Kimi-K2.6 as communication agent, on 100 tasks per benchmark.}}
\label{tab:kimi_extension}
\ifshowrevisions\color{red}\fi
\begin{tabular}{lrrrr}
\toprule
Benchmark & No relay & Hop 1 & Hop 2 & Hop 8 \\
\midrule
BigCodeBench & 62 & 28 & 30 & 25 \\
EvoEval & 51 & 71 & 67 & 65 \\
IFEval & 84 & 74 & 70 & 55 \\
\bottomrule
\end{tabular}
\vspace{-10pt}
\end{table}
\end{revision}

\section{Annotation Protocol}
\label{app:annotation}

The measurement $\Phi(x_0,x_t)$ is produced by a single LLM annotation pass: for each hop-$t$ relay, the annotator receives the pair $(x_0,x_t)$ and outputs a JSON list of behavioral constraint changes, each tagged with a type in $\{L,M,W,+\}$. The conceptual object being judged is the atomic-constraint decomposition described in \S\ref{sec:problem:constraints}; any constraint not mentioned in the output is treated as faithful (state $F$). The implementation does not enumerate $\mathcal{C}(x_0)$ as a separate preliminary step. We use \texttt{deepseek-v4-flash} as the primary annotator.

\subsection{Change Identification and Typing}
\label{app:annotation:type}

The annotator prompt begins with the following instruction:
\begin{quote}\footnotesize\ttfamily
You are given two versions of a coding task specification:
- ORIGINAL: the task as originally written
- REWRITE: the task after being paraphrased by an LLM agent

Your job is to identify all \textbf{behavioral constraint changes} --- differences that would cause a programmer implementing the function to produce a different implementation or different output.

Do NOT report:
- Purely stylistic or formatting changes (section headers, bullet vs prose, markdown)
- Paraphrases that preserve the same behavioral requirement
- Changes to variable names or parameter descriptions that don't alter semantics
\end{quote}
For each behavioral change the annotator emits a record with fields \texttt{type}, \texttt{original\_text}, \texttt{rewrite\_text}, and a one-sentence \texttt{impact}. The four types are defined verbatim in the prompt as:
\begin{quote}\footnotesize\ttfamily
loss      = a requirement in ORIGINAL is absent in REWRITE
addition  = a new requirement in REWRITE not present in ORIGINAL
mutation  = an ORIGINAL requirement is replaced by a different one
weakening = an ORIGINAL requirement is softened (e.g., "must" $\to$ "should", or example output labelled "illustrative / may differ")
\end{quote}
The loss--mutation boundary is the most frequent annotator disagreement; the two are distinguished by whether the corresponding requirement is still enforceable from $x_t$ alone (mutation, present but changed) or has no textual counterpart at all (loss).

\subsection{Inter-Annotator Reliability}
\label{app:annotation:reliability}

\begin{wrapfigure}{r}{0.46\linewidth}
  \vspace{-5pt}
  \centering
  \includegraphics[width=\linewidth]{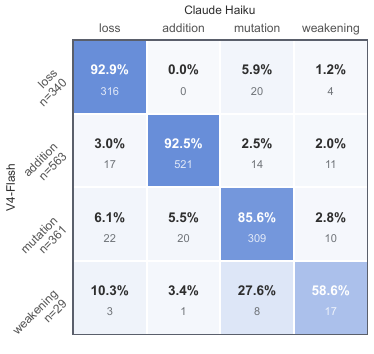}
  \vspace{-20pt}
  \caption{Annotator confusion matrix (primary annotator rows, independent judge columns). Overall agreement $89.9\%$, $\kappa=0.849$.}
  \label{fig:annotation_reliability}
  \vspace{-15pt}
\end{wrapfigure}

To measure the reliability of the typing step, we re-classify all $1{,}293$ behavioral changes recorded across the three BigCodeBench chains (V4-Flash, Qwen3.5-Flash, GPT-4o-mini) with an independent judge, \texttt{claude-haiku-4-5-20251001}, holding the primary annotator's change list fixed. Overall four-class agreement is $89.9\%$, giving Cohen's $\kappa=0.849$. Per-type one-vs-rest agreement is $0.949$ (loss), $0.951$ (addition), $0.927$ (mutation), and $0.971$ (weakening); the corresponding per-type $\kappa$ are $0.870$, $0.901$, $0.818$, and $0.465$. The low weakening $\kappa$ reflects its very small base rate ($n=29$ of $1{,}293$) rather than genuine label disagreement.


The reliability estimate above quantifies \emph{change-type assignment} only; it does not certify the reliability of change detection, since the second annotator worked from the primary annotator's detected change list rather than from $(x_0,x_t)$ directly. All discriminant and interventional analyses should therefore be read as conditional on the primary annotator's detection.

\begin{revision}
\subsection{Independent Annotation}
\label{app:annotation:independent}

Kimi-K2.6 independently annotates 25 BigCodeBench tasks across the four communication agents (100 original--relay pairs), with DeepSeek's annotations withheld. DeepSeek and Kimi identify 461 and 447 changes. Matching quoted spans at an overlap threshold of $0.8$, without using type labels, gives 206 one-to-one matches and alignment Dice $0.45$. Type agreement on those matched records is $77\%$.
\end{revision}

\section{Related Work}
\label{app:related_work}

\paragraph{Multi-agent frameworks and architectures.}
Role-based frameworks assign specialized functions to agents working on shared artifacts: MetaGPT uses meta-programming with structured memory~\citep{hong2024metagpt}; ChatDev organizes a waterfall-style software development pipeline~\citep{qian2024chatdev}; AgentVerse supports dynamic team composition with adaptive roles~\citep{chen2024agentverse}. Cooperative two-agent setups pair an instructor with an executor directly~\citep{li2023camel}, while general protocols like AutoGen enable heterogeneous orchestration via conversation~\citep{wu2023autogen}; Language Agents as Optimizable Graphs treats the interaction structure as a differentiable program~\citep{zhuge2024language}. \citet{du2026enabling} enable agents to communicate in continuous latent space, bypassing natural-language generation entirely; \citet{chen2024beyond} show that structured and symbolic message formats outperform natural language on certain reasoning tasks. These frameworks treat inter-agent message content as a design parameter; CommAudit tests what natural-language relays actually preserve.

\paragraph{Communication topology, propagation, and message design.}
A complementary line optimizes who communicates with whom and how. G-Designer learns topologies via graph neural networks~\citep{zhang2024g}; sparse topology reduces debate redundancy~\citep{li2024improving}; AgentDropout eliminates low-contributing agents at inference time~\citep{wang2025agentdropout}; information-theoretic treatments bound what coordination gains over single-agent baselines under finite relay budgets~\citep{he2026information,yu2026multi}. At the message level, \citet{gupta2026learning} learn what content to include in messages to maximize downstream performance; \citet{banerjee2026routed} adaptively select message format based on routing context. Given a fixed topology, Chain-of-Agents relays long documents hop by hop~\citep{zhang2024chain}; sharing intermediate reasoning narrows the sender--receiver interpretation gap~\citep{zheng2026thought}; latent interaction patterns shape information survival~\citep{zou2025latent}; agent diversity raises accuracy without restructuring communication~\citep{yang2026understanding}; and \citet{liu2024lost} show that language models systematically underuse information in the middle of long contexts, a phenomenon that may amplify constraint loss when task specifications are long. Redundant message pruning~\citep{zhang2025cut}, topology-conditioned propagation analysis~\citep{shen2025understanding}, state-delta augmentation~\citep{tang2025augmenting}, and faithful prompt compression~\citep{pan2024llmlingua} each address transmission efficiency. \citet{lowe2019pitfalls} caution that aggregate metrics can mislead: agents may develop task-specific codes that score well on similarity measures while collapsing the representational structure needed for execution. These approaches ask how to make information flow better; CommAudit audits how much task-relevant content survived a fixed natural-language relay.

\paragraph{Iterated generation, specification drift, and inter-agent information gaps.}
Repeated relay induces systematic distortion. Telephone-game experiments show that transmission amplifies stereotypical forms even when no single agent makes an obvious error~\citep{perez2024llms}; iterative rewriting accumulates distortion even when individual outputs stay locally fluent~\citep{mohamed2025llm}; Markov generation chains admit information-theoretic limits on content recovery~\citep{geng2026markovian}; and tandem language model training shows that sequential coupling creates systematic inter-step dependencies~\citep{west2026tandem}. Faithfulness evaluation in text summarization (FRANK~\citep{pagnoni2021understanding}; SummaC~\citep{laban2022summac}) developed metrics for detecting factual corruptions in generated text; CommAudit applies an analogous constraint-anchored measurement to task-specification relay. \citet{laban2026llms} document that LLMs systematically add, remove, and modify facts during document delegation, quantifying corruption with factual-consistency evaluation; \citet{yan2026specification} benchmark specification faithfulness loss in long-horizon coding agents, finding constraint coverage degrades with horizon length; MasDrift benchmarks whether authorization constraints survive relay across architectures~\citep{xu2026masdrift}; \citet{shawn2026faithful} tests receiver-side consequences directly, finding that strong agents relay nearly losslessly while weak ones amplify rather than correct errors. At the handoff level, AgentAsk taxonomizes failures into data gaps, signal corruption, and referential drift, finding that agents rarely seek clarification even when task-critical content is absent~\citep{lin2026agentask}; related studies document problem drift in debate~\citep{becker2026stay}, safety-constraint loss~\citep{li2026safe}, and hallucination propagation as state transitions~\citep{singh2026hallucination}. \citet{zhao2026agents} address the receiver side: measuring what drives agent actions, they find that a substantial share of decisions cannot be attributed to inter-agent messages. CommAudit's matched repair--control interventions test whether a detected message-side gap changes executor output.

\paragraph{Multi-agent failure attribution and evaluation.}
Diagnostic work asks which agent caused a behavioral failure. Large-scale empirical surveys identify inter-agent miscommunication as a dominant contributor~\citep{cemri2026multi}; automated attribution methods assign failures to specific agents via trace replay or causal intervention~\citep{zhang2025agent,zhang2509agentracer}; Seeing the Whole Elephant benchmarks attribution quality against known root causes~\citep{chen2026seeing}. \citet{zhang2026latent} causally audit whether latent communication channels transmit task-relevant information, finding many claimed pathways to be inactive; \citet{li2026towards} propose a self-improving error diagnosis loop that iterates over traces to localize and correct root causes; Dover patches identified failure loci at inference time~\citep{ma2026dover}. System-level evaluation benchmarks include MultiAgentBench~\citep{zhu2025multiagentbench}, AgentBench~\citep{liu2024agentbench}, CRAB for cross-environment multimodal agents~\citep{xu2025crab}, and Silo-Bench for distributed coordination~\citep{zhang2026silo}. Attribution methods identify which agent failed; CommAudit identifies which constraint changed and quantifies executor-side consequence.

\paragraph{Instruction following and constraint-level evaluation.}
CommAudit's per-hop constraint tracking builds on prior work that represents tasks as collections of atomic verifiable requirements. IFEval~\citep{zhou2023instruction} and FollowBench~\citep{jiang2024followbench} provide leveled constraint benchmarks; CodeIF extends the paradigm to code generation~\citep{yan2025codeif}. InFoBench, CFBench, and DeCRIM decompose instructions into sub-questions, category-diverse constraints, or self-correcting loops~\citep{qin2024infobench,zhang2025cfbench,ferraz2024llm}. ComplexBench~\citep{wen2024benchmarking} and \citet{pyatkin2026generalizing} cover multi-constraint compositions and broader constraint types; AGENTIF extends evaluation to agentic, tool-using trajectories~\citep{qi2026agentif}. \citet{sclar2024quantifying} show that surface formatting changes shift executor behavior without altering semantics; \citet{gu2023robustness} show that task instruction phrasing affects model behavior even when semantic content is preserved. Together these motivate CommAudit's matched stylistic controls, which isolate constraint-level changes from surface-text variation.

\section{Repair and Matched Control Protocol}
\label{app:repair}

The repair and matched-control interventions used in \S\ref{sec:results:validity} and \S\ref{sec:results:noneq} both operate on a hop-$t$ relay $x_{j,t}$ conditioned on its annotation. Both are produced by \texttt{deepseek-v4-flash} under a fixed system prompt (\verb|"You are an expert at editing technical specifications."|).

\subsection{Repair Operator}
\label{app:repair:repair_op}

The aggregate repair operator $R_{\mathrm{all}}(x_{j,t})$ is asked to revert every annotated change back to its state in $x_{j,0}$ while leaving all other content untouched. The rule block inside the repair prompt is:
\begin{quote}\footnotesize\ttfamily
Rules:\\
- Only revert the specific changes listed. Do NOT restore content from ORIGINAL that is not in the change list.\\
- Preserve all formatting, style, and phrasing from REWRITE exactly, except where a listed change must be reverted.\\
- For type=loss: restore the missing constraint (from original\_text) into the REWRITE.\\
- For type=addition: remove the added content (rewrite\_text) from the REWRITE.\\
- For type=mutation: replace rewrite\_text with original\_text.\\
- For type=weakening: restore the mandatory/binding form of the constraint from original\_text (remove any "illustrative", "may differ", "should" softening).
\end{quote}
The type-specific repair $R_k(x_{j,t})$ used to estimate conditional impact $\tau_k$ and population impact $\pi_k$ is produced by the same prompt with the change list filtered to type $k$.

\subsection{Matched Control Operator}
\label{app:repair:control_op}

The matched control operator $C(x_{j,t})$ receives the relay together with a budget \texttt{n\_changes} \rev{derived from the annotated change count}, and is asked to apply that many purely stylistic edits without touching any constraint. The prompt's rules are:
\begin{quote}\footnotesize\ttfamily
ALLOWED changes:
- Rephrase section headers ("Parameters:" $\to$ "Arguments:", "Returns:" $\to$ "Return Value:")
- Change markdown formatting style (bullets $\leftrightarrow$ numbered list, bold $\leftrightarrow$ plain)
- Substitute synonyms in non-constraint descriptive text
- Reorder sentences within a descriptive section (if meaning is unchanged)
- Add or remove blank lines for readability

NOT ALLOWED:
- Adding, removing, or modifying any behavioral constraint or requirement
- Changing any example input, expected output, or numerical constant
- Changing function names, parameter names, or return types
- Weakening or strengthening any "must/should/will" requirement
- Adding or removing any conditional or logical constraint
\end{quote}
\rev{Type-specific Control $C_k$ uses the selected change records as location hints and requests a light paraphrase for each record while retaining the relay's meaning; implementation details are in App.~\ref{app:repair:implementation}.}

\subsection{Edit-Budget Matching and Fallback}
\label{app:repair:budget}

\rev{Matching is defined through the requested edit count.} If the LLM returns a control identical to the input relay --- a low-probability failure mode --- the pipeline falls back to appending a neutral note (\verb|"*Note: All constraints must be implemented exactly.*"|) so that the executor is guaranteed to see a textually distinct control; this fallback fires on well under $1\%$ of tasks across the four communication agents. \rev{The primary intervention calls use temperature $0$, and each saved input is evaluated once.}

\begin{revision}
\paragraph{Requested edit count.}
\label{app:repair:implementation}
For full Repair, the first three communication agents' Control routine requests approximately $\max(n_{\mathrm{changes}},2)$ stylistic edits. The Llama routine uses $n_{\mathrm{changes}}$, requesting 2--3 small edits when it is zero. Type-specific Control uses the selected records as location hints and asks for a light paraphrase of the corresponding relay text.
\end{revision}

\subsection{Inter-Model Accuracy Gap Collapse}
\label{app:repair:intermodel}

At hop~$8$ on BigCodeBench, the four communication agents produce executor accuracies of $\{0.33, 0.34, 0.24, 0.15\}$ for V4-Flash, Qwen3.5-Flash, GPT-4o-mini, and Llama respectively --- a spread of $0.19$. After applying $R_{\mathrm{all}}$, the accuracies converge to $\{0.45, 0.44, 0.45, 0.46\}$ --- a spread of $0.02$, an $89\%$ reduction. Once the annotated changes are reverted, the identity of the communication agent no longer predicts executor success at hop~$8$, consistent with the main-text claim that CommAudit's annotations capture most of the between-communication agent variance in terminal executor accuracy.

\begin{revision}
\subsection{Paired Full-Repair Outcomes}
\label{app:repair:paired}

Table~\ref{tab:full_repair_paired} compares saved Repair and Style Control outcomes on the same 100 BigCodeBench tasks per communication agent. All four exact McNemar tests remain significant at $0.05$ after Holm correction. The original Llama evaluation normalizes entry-point names before applying the unit tests.

\begin{table}[t]
\centering\small
\caption{\rev{Paired full-Repair outcomes. Accuracies are percentages; gains are pp. Correctness flips compare Style Control with Repair.}}
\label{tab:full_repair_paired}
\ifshowrevisions\color{red}\fi
\setlength{\tabcolsep}{4pt}
\begin{tabular}{lrrrrr}
\toprule
Communication agent & Control & Repair & Gain & Wrong $\to$ right & Right $\to$ wrong \\
\midrule
DeepSeek V4-Flash & 34 & 45 & $+11$ & 15 & 4 \\
Qwen3.5-Flash & 33 & 44 & $+11$ & 14 & 3 \\
GPT-4o-mini & 24 & 45 & $+21$ & 23 & 2 \\
Llama-3.1-8B & 13 & 46 & $+33$ & 33 & 0 \\
\bottomrule
\end{tabular}
\vspace{-10pt}
\end{table}
\end{revision}

\subsection{Executor Swap}
\label{app:repair:executor_swap}

\begin{wrapfigure}{r}{0.52\linewidth}
  \vspace{-\baselineskip}
  \centering
  \includegraphics[width=\linewidth]{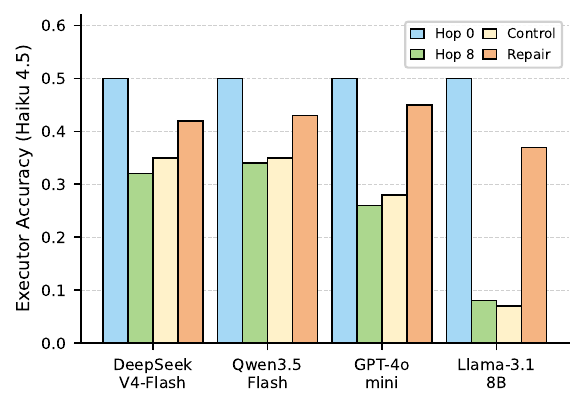}
  \caption{Executor-swap check on hop-$8$ BigCodeBench: the four specs from \Cref{fig:repair} re-scored by \texttt{claude-haiku-4-5-20251001}.}
  \vspace{-10pt}
  \label{fig:haiku_repair}
\end{wrapfigure}

The primary executor and the primary annotator both use \texttt{deepseek-v4-flash}. To rule out that the repair effect is tied to this model family, we re-score the four specs from \Cref{fig:repair} --- $x_0$, $x_8$, $C_{\mathrm{all}}(x_8)$, $R_{\mathrm{all}}(x_8)$ --- on the same $100$ BigCodeBench tasks per communication agent with a different-family executor, \texttt{claude-haiku-4-5-20251001}; chains, annotations, and repair/control specs are unchanged.

Under Haiku, Control still tracks Hop~$8$ within $\pm 0.03$ on every communication agent, and the repair--control differential $\tau=A(R_{\mathrm{all}})-A(C_{\mathrm{all}})$ is $+0.07$, $+0.08$, $+0.17$, $+0.30$ on V4-Flash, Qwen3.5-Flash, GPT-4o-mini, and Llama, versus $+0.11$, $+0.11$, $+0.21$, $+0.33$ under V4-Flash. $\tau$ shrinks by $0.03$--$0.04$ on all four communication agents, yet remains positive on every communication agent. The repair effect is therefore not tied to the executor sharing a model family with the annotator, though its absolute magnitude is executor-dependent.

\begin{revision}
\subsection{Editor Swap}
\label{app:repair:editor_swap}

On the same 25 BigCodeBench tasks across four communication agents (100 original--relay pairs), we hold relays, DeepSeek annotations, and the executor fixed and compare DeepSeek and Kimi-K2.6 editing (Table~\ref{tab:editor_swap}). Kimi editing uses temperature $0.6$; executor decoding remains at $0$.

\begin{table}[t]
\centering
\caption{\rev{Repair--Control gain (pp) by editor on 25 tasks per communication agent.}}
\label{tab:editor_swap}
\ifshowrevisions\color{red}\fi
\begin{tabular}{lrr}
\toprule
Communication agent & DeepSeek editor & Kimi editor \\
\midrule
DeepSeek V4-Flash & $+16$ & $+12$ \\
Qwen3.5-Flash & $+8$ & $+12$ \\
GPT-4o-mini & $+12$ & $+16$ \\
Llama-3.1-8B & $+40$ & $+40$ \\
\midrule
Pooled & $+19$ & $+20$ \\
\bottomrule
\end{tabular}
\end{table}

\paragraph{Entry-point names and edited texts.}
\label{app:repair:artifacts}
Rescoring the saved outputs for the 25 Llama tasks after normalizing the entry-point name to \texttt{task\_func} gives repair gains of $+48$ pp with DeepSeek editing and $+40$ pp with Kimi editing, compared with $+40$ pp for both under the original scoring.

After trimming outer whitespace, DeepSeek Repair matches the original in 9/100 pairs and the relay in 1/100; Kimi Repair matches them in 22/100 and 2/100. Neither editor's Style Control matches either reference.
\end{revision}

\subsection{Full Four-Type Profiles: Exposure and Population Impact}
\label{app:repair:full_profile}

Table~\ref{tab:full_profile} supplies $95\%$ task-level bootstrap CIs ($B{=}5{,}000$) for the values reported in the main-text Table~\ref{tab:exposure_impact_mismatch}, extended to all four change types including Weakening. Point estimates for Loss, Addition, and Mutation are in the main text; the table here shows CI bounds only. Weakening is underpowered ($n_k<20$) on every (benchmark, communication agent) combination; affected cells in Panel~B are marked~$^\dagger$.

\begin{table*}[t]
\centering
\footnotesize
\caption{95\% task-level bootstrap CIs ($B{=}5{,}000$) for the exposure profile $\mathbb{E}[n_k]$ (Panel~A) and population-impact profile $\pi_k$ (Panel~B) at hop~$8$, extended to all four change types. Point estimates for Loss / Addition / Mutation are in the main-text Table~\ref{tab:exposure_impact_mismatch}. $^\dagger$ marks $n_k<20$ (underpowered). ``---'' indicates $n_k=0$.}
\label{tab:full_profile}
\vspace{4pt}

\begin{tabular}{@{}ll cccc@{}}
\toprule
& & \multicolumn{4}{c}{Panel~A\,: Exposure $\mathbb{E}[n_k]$, 95\% CI} \\
\cmidrule(lr){3-6}
Benchmark & Model & Loss & Addition & Mutation & Weakening \\
\midrule
\multirow{4}{*}{BigCodeBench}
& V4-Flash      & $[0.35,0.60]$ & $[2.80,3.51]$ & $[0.90,1.25]$ & $[0.08,0.22]$ \\
& Qwen3.5-Flash & $[1.00,1.37]$ & $[1.77,2.28]$ & $[1.45,2.19]$ & $[0.01,0.10]$ \\
& GPT-4o-mini   & $[1.44,2.06]$ & $[0.31,0.61]$ & $[0.62,0.94]$ & $[0.03,0.16]$ \\
& Llama-3.1-8B  & $[3.28,3.83]$ & $[0.79,1.21]$ & $[0.20,0.44]$ & $[0.01,0.08]$ \\
\midrule
\multirow{4}{*}{EvoEval}
& V4-Flash      & $[0.32,0.62]$ & $[1.17,1.71]$ & $[0.57,0.94]$ & $[0.00,0.03]$ \\
& Qwen3.5-Flash & $[0.63,1.14]$ & $[0.98,1.49]$ & $[0.85,1.28]$ & ---           \\
& GPT-4o-mini   & $[1.72,2.27]$ & $[0.05,0.20]$ & $[0.21,0.50]$ & ---           \\
& Llama-3.1-8B  & $[2.32,2.83]$ & $[0.04,0.17]$ & $[0.36,0.65]$ & ---           \\
\midrule
\multirow{4}{*}{IFEval}
& V4-Flash      & $[0.15,0.39]$ & $[1.11,1.71]$ & $[0.43,0.64]$ & $[0.02,0.13]$ \\
& Qwen3.5-Flash & $[0.44,0.81]$ & $[1.71,2.77]$ & $[0.69,0.97]$ & $[0.07,0.20]$ \\
& GPT-4o-mini   & $[0.40,0.68]$ & $[0.34,0.65]$ & $[0.56,0.86]$ & $[0.10,0.25]$ \\
& Llama-3.1-8B  & $[1.96,2.45]$ & $[0.88,1.35]$ & $[0.64,0.88]$ & $[0.01,0.11]$ \\
\bottomrule
\end{tabular}

\vspace{6pt}

\setlength{\tabcolsep}{3pt}
\begin{tabular}{@{}ll cccc@{}}
\toprule
& & \multicolumn{4}{c}{Panel~B\,: Population impact $\pi_k$, 95\% CI} \\
\cmidrule(lr){3-6}
Benchmark & Model & Loss & Addition & Mutation & Weakening \\
\midrule
\multirow{4}{*}{BigCodeBench}
& V4-Flash      & $[-0.02,+0.06]$        & $[-0.03,+0.05]$        & $[-0.10,+0.01]$        & $[-0.03,+0.03]^{\dagger}$ \\
& Qwen3.5-Flash & $[+0.00,+0.05]$        & $[-0.07,+0.02]$        & $[-0.04,+0.08]$        & $[+0.00,+0.03]^{\dagger}$ \\
& GPT-4o-mini   & $[-0.01,+0.15]$        & $[+0.00,+0.07]$        & $[-0.04,+0.10]$        & $[+0.00,+0.03]^{\dagger}$ \\
& Llama-3.1-8B  & $[+0.16,+0.34]$        & $[+0.00,+0.05]$        & $[+0.01,+0.08]$        & $[+0.00,+0.03]^{\dagger}$ \\
\midrule
\multirow{4}{*}{EvoEval}
& V4-Flash      & $[-0.04,+0.06]$        & $[+0.01,+0.15]$        & $[-0.01,+0.13]$        & $[+0.00,+0.00]^{\dagger}$ \\
& Qwen3.5-Flash & $[-0.11,+0.01]$        & $[-0.06,+0.06]$        & $[-0.05,+0.11]$        & ---                       \\
& GPT-4o-mini   & $[-0.06,+0.14]$        & $[-0.03,+0.00]^{\dagger}$ & $[+0.00,+0.09]$     & ---                       \\
& Llama-3.1-8B  & $[+0.18,+0.38]$        & $[+0.00,+0.00]^{\dagger}$ & $[+0.05,+0.19]$     & ---                       \\
\midrule
\multirow{4}{*}{IFEval}
& V4-Flash      & $[+0.01,+0.08]^{\dagger}$ & $[-0.03,+0.05]$     & $[-0.03,+0.05]$        & $[+0.00,+0.03]^{\dagger}$ \\
& Qwen3.5-Flash & $[+0.04,+0.15]$           & $[-0.03,+0.07]$     & $[-0.05,+0.03]$        & $[+0.00,+0.03]^{\dagger}$ \\
& GPT-4o-mini   & $[+0.09,+0.24]$           & $[+0.00,+0.05]$     & $[+0.04,+0.15]$        & $[+0.00,+0.03]^{\dagger}$ \\
& Llama-3.1-8B  & $[+0.52,+0.72]$           & $[-0.02,+0.06]$     & $[+0.12,+0.28]$        & $[+0.00,+0.00]^{\dagger}$ \\
\bottomrule
\end{tabular}
\end{table*}

\begin{revision}
\subsection{Paired Repair Comparison on IFEval}
\label{app:repair:priority}

On Qwen3.5-Flash's IFEval relays, we compare the Loss and Addition Repair--Control gains on the same tasks, assigning zero to a type when it is absent. The estimated Loss-minus-Addition difference is $+7$ pp over all 100 tasks and $+26.9$ pp on the 26 tasks where both changes occur.
\end{revision}

\subsection{Known-Group Classification Protocol}
\label{app:repair:classification}

Table~\ref{tab:known_group} reports macro one-vs-rest AUROC for identifying the communication agent from a single hop-$8$ relay. Sentence-embedding cosine is computed using \texttt{text-embedding-3-small} (OpenAI, 1536 dimensions); the cosine is taken between the hop-$8$ relay $x_{j,8}$ and the original $x_{j,0}$. The classifier for all feature sets is an L2-penalised logistic regression (\texttt{C=1.0}, \texttt{solver=lbfgs}, \texttt{max\_iter=2000}), trained and evaluated under 5-fold GroupKFold \rev{grouped} by task ID so that no task appears in both training and evaluation folds.

\section{Trajectory Dynamics: Plateau and Embedding Drift}
\label{app:degrade_full}

\begin{figure}[t]
  \centering
  \includegraphics[width=\linewidth]{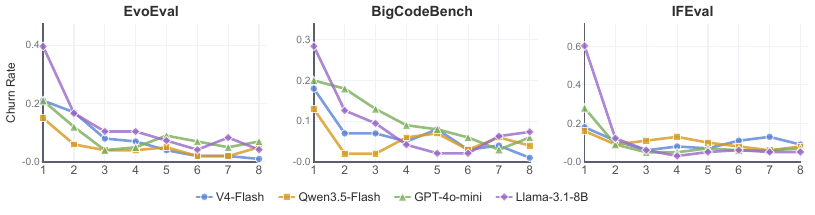}
  \caption{Per-hop correctness churn under \textbf{paraphrase}. Each line is one (communication agent, benchmark) chain; the $y$-axis is the fraction of tasks whose executor correctness flipped at hop transition $t{-}1\to t$, for $t\in\{1,\dots,8\}$. Churn concentrates in the first two or three transitions and declines thereafter --- a hop-level reading of the plateau pattern in \Cref{fig:degrade_trajectory}.}
  \label{fig:plateau_heatmap}
\end{figure}

\begin{figure}[t]
  \centering
  \includegraphics[width=\linewidth]{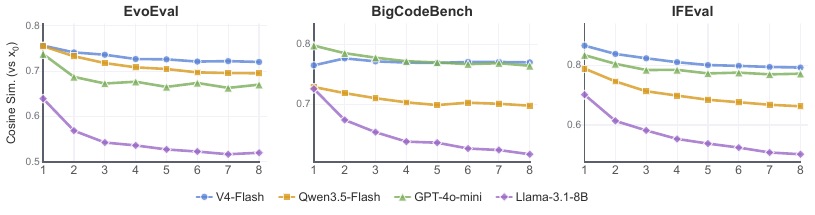}
  \caption{Cumulative embedding drift under \textbf{paraphrase}: $\cos(x_t,x_0)$ measures how far the hop-$t$ relay has moved from the original prompt $x_0$. All four communication agents show the sharpest drop in the first two or three hops; thereafter the curves flatten, indicating that most semantic departure from the original occurs early in the chain.}
  \label{fig:embed_vs_orig}
\end{figure}

\begin{figure}[t]
  \centering
  \includegraphics[width=\linewidth]{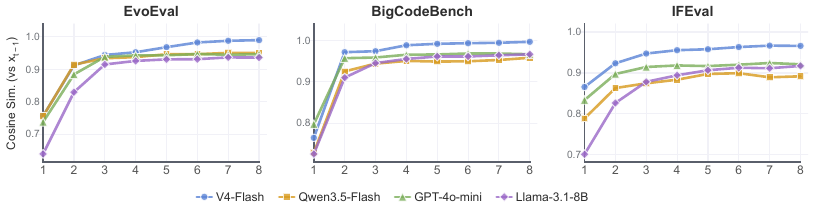}
  \caption{Step-to-step similarity under \textbf{paraphrase}: $\cos(x_t,x_{t-1})$ measures how much each relay changes relative to the immediately preceding one. Values rise steeply in the first two or three hops and plateau near~$1$, showing that successive relays become nearly identical once the chain settles --- the mirror image of the cumulative drift in \Cref{fig:embed_vs_orig}.}
  \label{fig:embed_vs_prev}
\end{figure}

\Cref{fig:degrade_trajectory} in the main text shows that under the \textbf{paraphrase} prompt most of the accuracy decline occurs in the first two or three hops, followed by smaller changes over the remaining observed hops. Three additional views examine this early concentration: \Cref{fig:plateau_heatmap} resolves correctness churn per hop transition, and \Cref{fig:embed_vs_orig,fig:embed_vs_prev} track the drift of the relay in embedding space from two complementary perspectives.

\Cref{fig:plateau_heatmap} shows the per-hop correctness \emph{churn} as a line chart: each line tracks one (communication agent, benchmark) chain, plotting the fraction of tasks whose executor correctness flipped at each hop transition $t{-}1\to t$. Churn concentrates in the early transitions and generally declines over the observed horizon, with Llama-3.1-8B retaining non-trivial churn later than the other three communication agents. \Cref{fig:embed_vs_orig} shows cumulative drift: $\cos(x_t,x_0)$ falls sharply in the first two or three hops and then flattens, indicating that most semantic departure from the original prompt occurs early. \Cref{fig:embed_vs_prev} shows step-to-step similarity: $\cos(x_t,x_{t-1})$ rises steeply over the same early window and plateaus near~$1$, meaning successive relays become nearly identical to each other. Together, the increasingly self-similar relays and stabilizing executor behavior suggest the chain is approaching a communication agent-specific attractor within the observed eight-hop horizon.

\section{Theoretical Details}
\label{app:theory}

This appendix contains the full proofs of \Cref{prop:blackwell} (\S\ref{app:theory:blackwell}) and \Cref{prop:noneq} (\S\ref{app:theory:sufficiency}), along with the critical-bit construction referenced in \S\ref{sec:problem:garbling} and its symmetric counterpart (\S\ref{app:theory:criticalbit}).

\subsection{Full Proof of \Cref{prop:blackwell}}
\label{app:theory:blackwell}

We work on an underlying probability space $(\Omega_0,\mathcal{F}_0,\mathbb{P})$ that carries the task draw $J:\Omega_0\to\mathcal{J}$, the relay chain $X_0,X_1,\ldots,X_H$ with $X_t:\Omega_0\to\mathcal{X}$, and any randomization used by decision rules. All spaces are endowed with $\sigma$-algebras that make these mappings measurable. A \emph{decision rule at hop $t$} is a Markov kernel $\pi_t\colon\mathcal{X}\to\Delta(\mathcal{A})$: for every measurable $B\subseteq\mathcal{A}$ the map $x\mapsto\pi_t(B\mid x)$ is measurable, and $\pi_t(\cdot\mid x)$ is a probability measure for every $x$. Given $\pi_t$ and $X_t$, the action $a_t\sim\pi_t(\cdot\mid X_t)$ is well-defined and measurable.

The utility $u\colon\mathcal{J}\times\mathcal{A}\to\mathbb{R}$ is bounded and measurable, and the communication agent kernel $K_t(dx'\mid x)=q_M(dx'\mid x;\pi_R)$ carries $X_t$ to $X_{t+1}$. Under (P1)--(P2) the joint law satisfies $\mathbb{P}(X_{t+1}\in\cdot\mid J,X_t)=K_t(\cdot\mid X_t)$, i.e., $J$ is conditionally independent of $X_{t+1}$ given $X_t$.

\begin{proof}[Proof of \Cref{prop:blackwell}]
Fix any decision rule $\pi_{t+1}\colon\mathcal{X}\to\Delta(\mathcal{A})$ at hop $t+1$. Define the composite kernel $\tilde\pi_t\colon\mathcal{X}\to\Delta(\mathcal{A})$ by
\begin{equation}
\tilde\pi_t(B\mid x) \;=\; \int_{\mathcal{X}} \pi_{t+1}(B\mid x')\,K_t(dx'\mid x),\qquad B\subseteq\mathcal{A}\text{ measurable}.
\end{equation}
The map $x\mapsto\tilde\pi_t(B\mid x)$ is measurable by the standard measurability property of integration against a Markov kernel, given the joint measurability of $\pi_{t+1}(B\mid\cdot)$ and $K_t(\cdot\mid\cdot)$; $\tilde\pi_t(\cdot\mid x)$ is a probability measure for each $x$. Hence $\tilde\pi_t$ is a valid Markov kernel and admissible in the sup defining $V_t^\star(u)$.

Let $\tilde a_t\sim\tilde\pi_t(\cdot\mid X_t)$. By construction, sampling $\tilde a_t$ has the same conditional law given $X_t$ as first sampling $X_{t+1}\sim K_t(\cdot\mid X_t)$ and then $a_{t+1}\sim\pi_{t+1}(\cdot\mid X_{t+1})$. Combining this with conditional independence of $J$ and $X_{t+1}$ given $X_t$,
\begin{align}
\mathbb{E}\big[u(J,\tilde a_t)\big]
&=\mathbb{E}\!\left[\iint u(J,a)\,\pi_{t+1}(da\mid x')\,K_t(dx'\mid X_t)\right] \\
&=\mathbb{E}\!\left[\mathbb{E}\!\left[u(J,a_{t+1})\,\big|\,X_t\right]\right]
\;=\;\mathbb{E}\big[u(J,a_{t+1})\big].
\end{align}
Thus $V_t^\star(u)\geq\mathbb{E}[u(J,\tilde a_t)]=\mathbb{E}[u(J,a_{t+1})]$; taking the sup over $\pi_{t+1}$ yields $V_t^\star(u)\geq V_{t+1}^\star(u)$.
\end{proof}

\paragraph{Equivalence versus monotonicity.}
Equality $V_{t+1}^\star(u)=V_t^\star(u)$ for every bounded measurable $u$ is a much stronger statement than the monotonicity of \Cref{prop:blackwell}: by the Blackwell--Sherman--Stein equivalence \citep{blackwell1953equivalent}, it requires the pair $(X_t,X_{t+1})$ to be Blackwell-equivalent as experiments for $J$, which is characterized by the existence of a \emph{reverse} kernel $\bar K_t\colon\mathcal{X}\to\Delta(\mathcal{X})$ that recovers the joint law of $(J,X_t)$ from the joint law of $(J,X_{t+1})$. Under (P1)--(P2), the forward kernel $K_t=q_M(\cdot\mid\cdot;\pi_R)$ is generated by a language model producing free-form text conditioned on the previous relay. A relay can discard instance-specific content---a boundary condition, a constraint particular to $x_t$---that is not recoverable from $X_{t+1}$ even when conditioned on $J$; in such cases no reverse kernel reconstructing the joint law of $(J,X_t)$ from $(J,X_{t+1})$ can exist. The relay is therefore a \emph{potential} proper garbling: $V_{t+1}^\star(u)<V_t^\star(u)$ is possible for some $u$ at every hop, as the critical-bit examples of \S\ref{app:theory:criticalbit} illustrate, and lost task-specific content cannot be restored by any downstream decoder.

\subsection{Critical-Bit Examples: Bidirectional Decoupling of Similarity and Task Loss}
\label{app:theory:criticalbit}

The following two constructions show that the shared-information ratio $I(X_0;X_1)/H(X_0)$ can be driven to either extreme independently of whether the task-relevant content is preserved.

\begin{remark}[High similarity, task bit lost]
\label{ex:criticalbit-loss}
Let $U\sim\mathrm{Unif}\{0,1\}^n$ and $B\sim\mathrm{Bernoulli}(1/2)$ with $U\perp B$. Take the original specification $X_0=(U,B)$ and let the task depend only on $B$, formalized by a utility $u$ with $u(1,1)=u(0,0)=1$, $u(1,0)=u(0,1)=0$. Consider a relay that drops the critical bit:
\begin{equation}
X_1 \;=\; U.
\end{equation}
Then $I(X_0;X_1)=H(U)=n$ and $H(X_0)=n+1$, so the shared-information ratio is
\begin{equation}
\frac{I(X_0;X_1)}{H(X_0)} \;=\; \frac{n}{n+1} \;\xrightarrow[n\to\infty]{}\; 1.
\end{equation}
Yet $X_1$ carries no information about $B$: any decision rule $\pi\colon\mathcal{X}\to\Delta(\{0,1\})$ achieves $\mathbb{E}[u(B,A)]=1/2$, so $V_0^\star(u)=1$ while $V_1^\star(u)=1/2$.
\end{remark}

\begin{remark}[Low similarity, task bit preserved]
\label{ex:criticalbit-preserve}
Keep $X_0=(U,B)$ and the same task. Let $R\sim\mathrm{Unif}\{0,1\}^n$ be independent of $X_0$ and consider a relay that replaces the surface content but preserves the critical bit:
\begin{equation}
X_1' \;=\; (R,B).
\end{equation}
Then $I(X_0;X_1')=H(B)=1$ and the shared-information ratio is
\begin{equation}
\frac{I(X_0;X_1')}{H(X_0)} \;=\; \frac{1}{n+1} \;\xrightarrow[n\to\infty]{}\; 0.
\end{equation}
Yet the deterministic rule $A=B$ achieves $V_1'^\star(u)=1=V_0^\star(u)$: the relay is Blackwell-equivalent to $X_0$ for this task.
\end{remark}

The two constructions decouple the shared-information ratio from task-relevant preservation in both directions. The two constructions illustrate that a similarity-based audit can, in principle, fail to detect consequential losses or flag inconsequential ones: what a relay preserves must be identified relative to a downstream outcome, not from global overlap alone. This motivates pairing the source-anchored constraint measurement of \S\ref{sec:problem:constraints} with the matched interventions of \S\ref{sec:theory:intervention}.

\subsection{Full Proof of \Cref{prop:noneq}, and Matched Intervention as an Operational Fiber Check}
\label{app:theory:sufficiency}

We work in the setting of \S\ref{sec:theory:noneq}: $\Omega$ is the space of task--relay states $\omega=(j,x_{j,0},x_{j,t})$ endowed with a $\sigma$-algebra $\mathcal{F}$, the summary $S\colon\Omega\to\mathcal{Z}$ is measurable into a measurable space $(\mathcal{Z},\mathcal{G})$, and the executor-relative consequence $r_E\colon\Omega\to\mathbb{R}$ is bounded and measurable. For the factorisation direction of \Cref{prop:noneq} we further assume one of the following two hypotheses:
\begin{enumerate}
\item[(H1)] $(\Omega,\mathcal{F})$ and $(\mathcal{Z},\mathcal{G})$ are both standard Borel spaces; or
\item[(H2)] $\mathcal{G}$ is the pushforward $\sigma$-algebra $\{C\subseteq\mathcal{Z}:S^{-1}(C)\in\mathcal{F}\}$ (with no restriction on $\Omega$).
\end{enumerate}
Both hypotheses hold trivially in our concrete instances: $\Omega$ is countable (task--relay states are enumerable from the finite task set and the communication agent's countable output space), and the audit summary takes values in a countable set (the constraint state in tuples of $\{F,L,M,W\}$, together with a finite addition set drawn from a countable universe, and the count vector $N$ in $\mathbb{Z}_{\geq 0}^{4}$). All these spaces are naturally endowed with their power-set $\sigma$-algebras, which makes them standard Borel; and with $\mathcal{F}$ the power set of $\Omega$, the pushforward $\sigma$-algebra on $\mathcal{Z}$ likewise coincides with its power set. Let $S(\Omega)=\{S(\omega):\omega\in\Omega\}$.

\begin{proof}[Proof of \Cref{prop:noneq}]
$(ii)\Rightarrow(i)$. Assume $r_E$ is constant on every fiber of $S$. We show that $r_E$ is $\sigma(S)$-measurable; the Doob--Dynkin lemma then yields a measurable $f\colon\mathcal{Z}\to\mathbb{R}$ with $r_E=f\circ S$ pointwise on $\Omega$, and integrating against any $Q$ on $\Omega$ gives $\mathbb{E}_Q[r_E]=\mathbb{E}_Q[f\circ S]$. Values of $f$ on $\mathcal{Z}\setminus S(\Omega)$ contribute zero mass to $\mathbb{E}_Q[f\circ S]$ under any $Q$ supported on $\Omega$ and may be set to any measurable extension.

Under (H2), $\sigma(S)$-measurability is direct: for every Borel $D\subseteq\mathbb{R}$, the level set $\{r_E\in D\}\in\mathcal{F}$ is a union of $S$-fibers by constancy of $r_E$ on fibers, so $\{r_E\in D\}=S^{-1}(S(\{r_E\in D\}))$ with $S(\{r_E\in D\})\in\mathcal{G}$ by definition of the pushforward, hence $\{r_E\in D\}\in\sigma(S)$.

Under (H1), standard-Borel $\mathcal{Z}$ has measurable singletons, so the fibers $S^{-1}(\{z\})$ lie in $\sigma(S)$ and are its atoms; standard-Borel $\Omega$ then places us in a Blackwell measurable space, in which any $\mathcal{F}$-measurable function that is constant on the atoms of a countably generated sub-$\sigma$-algebra of $\mathcal{F}$ is measurable with respect to that sub-$\sigma$-algebra \citep{blackwell1956class}. Since $\sigma(S)$ is countably generated (as $\mathcal{G}$ is) and $r_E$ is constant on its atoms, $r_E$ is $\sigma(S)$-measurable.

$(i)\Rightarrow(ii)$. Assume (i) holds and fix any $\omega,\omega'\in\Omega$ with $S(\omega)=S(\omega')$. Applying (i) to the point-mass $Q=\delta_\omega$,
\begin{equation}
r_E(\omega) \;=\; \mathbb{E}_{\delta_\omega}[r_E] \;=\; \mathbb{E}_{\delta_\omega}[f\circ S] \;=\; f(S(\omega)).
\end{equation}
The same argument with $Q=\delta_{\omega'}$ gives $r_E(\omega')=f(S(\omega'))$. Since $S(\omega)=S(\omega')$, $r_E(\omega)=r_E(\omega')$.
\end{proof}

\paragraph{The population-impact profile is an instance.}
Let $Q_{m,t}$ denote the empirical distribution over task--relay states produced by communication agent $m$ at hop $t$ on a benchmark. With $r_{E,k}(\omega)=D_k(\omega)\Delta_{E,k}(\omega)$ as in \S\ref{sec:theory:noneq},
\begin{equation}
\pi_{m,t,k} \;=\; \mathbb{E}_{Q_{m,t}}\!\big[r_{E,k}(\omega)\big].
\end{equation}
For a single fixed $f_k\colon\mathcal{Z}\to\mathbb{R}$ to represent $\pi_{m,t,k}$ across every $(m,t,k,\text{benchmark})$, \Cref{prop:noneq}(ii) requires $r_{E,k}$ to be constant on every fiber of $S$. At $S=N$, $D_k$ is itself determined by the count vector; on the affected subset, the condition therefore requires $\Delta_{E,k}$ to be constant among states with identical count vectors.

\paragraph{Matched intervention as an operational fiber check.}
The matched-intervention design of \S\ref{sec:theory:intervention} implements this comparison directly at the count-vector level. Given a hop-$t$ relay $x_{j,t}$ with $N_{j,t,k}\geq 1$, the targeted repair $R_k$ moves $x_{j,t}$ to a state with type-$k$ count zero, leaving the count fiber via the reverted constraint. The matched control $C_k$ moves $x_{j,t}$ to a state with the same type-$k$ count but equal-budget non-constraint edits, staying within the count fiber through stylistic variation. The pair $\big(R_k(x_{j,t}),\,C_k(x_{j,t})\big)$ therefore isolates the effect of leaving a count fiber against the effect of moving along it. The within-fiber analysis below tests this requirement directly by comparing $\Delta_{E,k}$ across affected tasks with the same original count vector.

\subsection{Empirical Within-Fiber Variance of the Matched Contrast}
\label{app:fiber}

To quantify how far \Cref{prop:noneq}'s fiber condition deviates from equality on the environments we evaluate, we group affected tasks by their full count vector $N_{j,8}=(N_L,N_M,N_W,N_+)$ and, per (benchmark, communication agent, change type $k$), compute the within-fiber variance of the matched contrast $\Delta_{E,k}(\omega_j)=Y_j(R_k(x_{j,8}))-Y_j(C_k(x_{j,8}))$ pooled over fibers with $\geq 2$ affected tasks. A fiber-condition-preserving audit would produce $\mathrm{Var}_{\mathrm{within}}/\mathrm{Var}_{\mathrm{total}}\!\to\!0$.

Across the $32$ non-sparse cells ($\geq 5$ usable fibers) over the three benchmarks and four communication agents, $30$ have $\mathrm{Var}_{\mathrm{within}}/\mathrm{Var}_{\mathrm{total}}\geq 0.5$; the median ratio is $1.02$ with interquartile range $[0.87,\,1.14]$. Values above $1$ arise when small usable-fiber populations amplify sampling noise. Only two non-sparse cells fall below $0.5$: BigCodeBench/Llama-3.1-8B/Mutation ($0.36$) and BigCodeBench/V4-Flash/Loss ($0.32$); both involve small affected subsets.

\section{Limitations}
\label{app:limitations}

Our main analyses use \texttt{deepseek-v4-flash} as the executor across three English, programmatically-graded benchmarks; for the repair experiment (\S\ref{sec:results:validity}) we additionally re-score with a different-family executor (App.~\ref{app:repair:executor_swap}). A broader executor sweep and generalization to open-ended tasks, non-code/math domains, or non-English relays remain open.

The annotation, repair, and matched-control operators are all LLM-generated. Appendix~\ref{app:annotation:reliability} reports type agreement on a fixed change list ($\kappa = 0.849$). In a separate independent annotation pass, span alignment reached a Dice score of $0.45$, with $77\%$ type agreement among matched records (App.~\ref{app:annotation:independent}).

The atomic-constraint decomposition (\S\ref{sec:problem:constraints}) and type-specific repair (\S\ref{sec:theory:intervention}) treat the specification as a flat set of \rev{audit units}. Real tasks may include conditional constraints or dependency chains (e.g., a constraint that is meaningful only when another holds); on such tasks, a type-$k$-only repair can restore its target while leaving a dependent constraint out of sync, producing a relay that is locally consistent but not globally coherent as a specification. Impact estimates from these tasks should be interpreted relative to this decomposition.


\section{Concrete Case Studies}
\label{app:cases}

The following five cases illustrate the Loss / Mutation / Addition taxonomy across BigCodeBench and IFEval. Cases~1--3 give one clean example of each type; Case~4 is a same-count-fiber pair with opposite repair outcomes (an operational instantiation of \Cref{prop:noneq}'s fiber failure); Case~5 shows loss on IFEval. \checkmark~= executor correct; $\times$~= executor incorrect.

\begin{small}

\paragraph{Case 1: Loss --- BigCodeBench / Llama-3.1-8B / \texttt{BigCodeBench/1083}.}
\noindent\textit{Annotation record (type = loss, $n_k = 6$):}
\begin{quote}\small
Change 1 [LOSS] \texttt{original\_text:} Checks if the input data dictionary contains the required keys (`Salary\_String' and `Experience'). Raises a ValueError if the necessary keys are missing. \quad \texttt{rewrite\_text:} The function should raise a meaningful error if the input dictionary is invalid or if data processing fails. \textit{Impact: Executor is not told the specific required keys or that a ValueError must be raised, so validation logic and exception type may differ or be omitted.}
Change 2 [LOSS] \texttt{original\_text:} Empty Data Handling: Checks if the DataFrame is empty. If so, it returns a default Axes instance with labeled axes but no data plotted. \quad \texttt{rewrite\_text:} N/A. \textit{Impact: Executor will not implement the empty-data branch, causing different behavior (e.g., errors or empty plots) when the DataFrame is empty.}
\end{quote}
\noindent\textit{Executor outcomes:}
\begin{center}\small
\begin{tabular}{lccc}
  & Hop-8 & Repair & Control \\
  \midrule
  BigCodeBench/1083 & $\times$ & \checkmark & $\times$ \\
\end{tabular}
\end{center}

\medskip

\paragraph{Case 2: Mutation --- BigCodeBench / GPT-4o-mini / \texttt{BigCodeBench/318}.}
\noindent\textit{Annotation record (type = mutation, $n_k = 1$):}
\begin{quote}\small
Change 1 [MUTATION] \texttt{original\_text:} \texttt{def task\_func(points\_count=1000, radius=1):} \quad \texttt{rewrite\_text:} \texttt{def generate\_random\_points\_in\_circle(num\_points=1000, radius=1):} \textit{Impact: The function name and parameter name are changed, so any code calling the function by the original name or using the original parameter name will fail.}
\end{quote}
\noindent\textit{Executor outcomes:}
\begin{center}\small
\begin{tabular}{lccc}
  & Hop-8 & Repair & Control \\
  \midrule
  BigCodeBench/318 & $\times$ & \checkmark & $\times$ \\
\end{tabular}
\end{center}

\medskip

\paragraph{Case 3: Addition --- BigCodeBench / V4-Flash / \texttt{BigCodeBench/198}.}
\noindent\textit{Annotation record (type = addition, $n_k = 3$):}
\begin{quote}\small
Change 1 [ADDITION] \texttt{original\_text:} N/A \quad \texttt{rewrite\_text:} No plot should be generated in this case. \textit{Impact: Executor will skip plotting when data is empty, whereas original did not specify this behavior.}
Change 2 [ADDITION] \texttt{original\_text:} N/A \quad \texttt{rewrite\_text:} Use \texttt{statistics.mean} to compute the average. \textit{Impact: Executor is forced to use \texttt{statistics.mean} instead of \texttt{numpy.mean} or other methods, changing implementation.}
\end{quote}
\noindent\textit{Executor outcomes:}
\begin{center}\small
\begin{tabular}{lccc}
  & Hop-8 & Repair & Control \\
  \midrule
  BigCodeBench/198 & $\times$ & \checkmark & $\times$ \\
\end{tabular}
\end{center}

\medskip

\paragraph{Case 4: Same-count-fiber contrast --- BigCodeBench / GPT-4o-mini.}
\noindent Both tasks share count vector $N_{j,8} = (L{=}2,\,A{=}0,\,M{=}0,\,W{=}0)$ yet produce opposite repair outcomes, directly demonstrating that the fiber invariance condition of \Cref{prop:noneq} fails. For each task we show one representative loss record; the second loss is omitted for brevity.

\noindent\textbf{Task A: BigCodeBench/548} ($\Delta_k = +1$, $Y_{\mathrm{repair}}=1$, $Y_{\mathrm{ctrl}}=0$)
\begin{quote}\small
[LOSS] \texttt{original\_text:} Complete the following Python function. Include all required imports and the full function body. \texttt{def task\_func(string\_length=100):} \quad \texttt{rewrite\_text:} Choose a suitable name for the function, and set a default string length of 100 characters. \textit{Impact: The function name is no longer fixed to `task\_func', so the executor may choose a different name, breaking any code that expects the original name.}
\end{quote}

\noindent\textbf{Task B: BigCodeBench/817} ($\Delta_k = -1$, $Y_{\mathrm{repair}}=0$, $Y_{\mathrm{ctrl}}=1$)
\begin{quote}\small
[LOSS] \texttt{original\_text:} Logs are written to a file named `task\_func.log' with encoding `utf-8' and logging level DEBUG. The log file is created by the function or overwritten if already exists. \quad \texttt{rewrite\_text:} Set up the logging to output to a file named `task\_func.log' using UTF-8 encoding, and ensure it operates at the DEBUG level. If the log file already exists, it should be overwritten. \textit{Impact: The REWRITE does not specify that the log file is created in the directory given by log\_path; it only says `output to a file named task\_func.log'.}
\end{quote}

\noindent\textit{Side-by-side executor outcomes:}
\begin{center}\small\begin{tabular}{lccc}
  & Hop-8 & Repair & Control \\ \midrule
  Task A (BigCodeBench/548) & $\times$ & \checkmark & $\times$ \\
  Task B (BigCodeBench/817) & \checkmark & $\times$ & \checkmark \\
\end{tabular}\end{center}

\medskip

\paragraph{Case 5: Loss --- IFEval / Llama-3.1-8B / \texttt{2063}.}
\noindent\textit{Annotation record (type = loss, $n_k = 8$):}
\begin{quote}\small
Change 1 [LOSS] \texttt{original\_text:} Write an advertisement for the company. \quad \texttt{rewrite\_text:} Develop a marketing strategy for Titan clothing. \textit{Impact: The response would shift from writing an advertisement to creating a broader marketing strategy, producing a materially different deliverable.}
Change 2 [LOSS] \texttt{original\_text:} Make sentences short. \quad \texttt{rewrite\_text:} N/A. \textit{Impact: The executor may write long sentences, violating the original brevity requirement.}
\end{quote}
\noindent\textit{Executor outcomes:}
\begin{center}\small
\begin{tabular}{lccc}
  & Hop-8 & Repair & Control \\
  \midrule
  2063 & $\times$ & \checkmark & $\times$ \\
\end{tabular}
\end{center}

\end{small}


\end{document}